\documentclass[runningheads]{llncs}

\usepackage{amsmath,amssymb,mathtools}
\usepackage{mathrsfs}
\usepackage{bm}
\usepackage{enumitem}
\usepackage{xcolor}
\usepackage[normalem]{ulem}

\usepackage{graphicx}
\usepackage{array,tabularx}

\spnewtheorem{construction}{Construction}{\bfseries}{\rmfamily}
\spnewtheorem{assumption}[theorem]{Assumption}{\bfseries}{\rmfamily}
\spnewtheorem{fact}[theorem]{Fact}{\bfseries}{\itshape}
    
\PassOptionsToPackage{hypertexnames=false}{hyperref}
\usepackage{hyperref}
\hypersetup{colorlinks=true,linkcolor=blue!60!black,citecolor=blue!60!black,urlcolor=blue!60!black}

\newcommand{\negl}{\ensuremath{\mathsf{negl}}}
\newcommand{\poly}{\ensuremath{\mathrm{poly}}}

\newcommand{\PoQW}{\textsf{PoQW}}
\newcommand{\PoW}{\textsf{PoW}}

\newcommand{\ket}[1]{\lvert #1 \rangle}

\usepackage{etoolbox}
\AtEndEnvironment{proof}{%
  \unskip\nobreak\hfill\ensuremath{\blacksquare}%
}

\title{Quantum Bitcoin: Quantum Work with Classical Verification}
\titlerunning{Quantum Bitcoin: Quantum Work with Classical Verification}
\author{Mohammed Barhoush \and Ramis Movassagh}
\institute{IonQ Inc.}

\begin{document}

\maketitle

\begin{abstract}
Proof of work (\PoW) is central to the security of many cryptocurrencies such as Bitcoin. In such systems, \PoW\ enables new blocks of transactions to be validated and added to the blockchain. A \PoW\ puzzle may require significant computational work to solve, but its solution can be verified quickly. A \emph{proof of quantum work} (\PoQW) is a puzzle designed so that generating a proof requires \emph{quantum} computation. However, previous \PoQW\ proposals lacked two important features. First, verification should use a public classical algorithm, allowing anyone to verify a proof. Second, capturing the notion of ``quantum work'' requires a lower bound on the amount of quantum computation needed to produce a proof.

We give two \PoQW\ constructions with deterministic public classical verification in the quantum random-oracle model {(\textsf{QROM})}. Both built on the Yamakawa--Zhandry relation (FOCS'22), which is a puzzle that admits an efficient quantum algorithm but is hard for classical algorithms. In the first construction the mining requires a quantum computer, but most of the ``work'' can nevertheless be done through a classical search. 
The second \PoQW\ ensures that the work done in mining is quantum. We prove that any successful miner must make a number of quantum oracle queries that grows with the difficulty of the puzzle, even with polynomially many classical queries. Verification remains classically efficient, but its cost grows with the difficulty.
Using Fiat--Shamir sampling and Merkle trees, we improve the  efficiency by reducing both the proof-length and verification cost while preserving the quantum-work lower bound.

\end{abstract}

\setcounter{secnumdepth}{3}
    \setcounter{tocdepth}{3}
    \newpage
   \tableofcontents 
 \newpage
\section{Introduction}\label{sec:intro}

\subsection{Background}\label{sec:background}
Bitcoin is a decentralized currency that relies on proof of work (\PoW) for its security~\cite{Nakamoto08}. It involves a process termed \emph{mining} where a miner  produces new blocks of transactions together with publicly verifiable proofs validating the transactions. Given the computational effort usually required to produce such a proof, this process is termed \PoW. The beauty of this system is that the computational effort incurs a cost on miners which motivates them to only validate honest transactions.

Bitcoin consists of a chain of linked blocks, each containing new transactions and a proof of work that commits to those transactions and the previous block. At a high level, producing this proof requires finding a string $r$ such that the value $H(\textsf{prev},\textsf{tx},r)$ of a public hash function falls below a specified target, where $\textsf{prev}$ is the previous block header and \textsf{tx} is the new transaction. This mining process has a useful asymmetry. While finding a hash below the target usually requires many evaluations, checking the
proof-of-work condition requires only one hash evaluation.  This gap between production and
verification is central to \PoW\ and to its practicality~\cite{GKL15,PSS17,CGKSW19}.

A natural idea is to replace the classical hash search with
a task that only a quantum computer can perform, yielding a \emph{proof of
quantum work} (\PoQW).  The appeal is that quantum tasks may in principle be more
energy-efficient per unit of hardness than classical mining, since part of
the hardness lies in operating a quantum computer. {By moving the hardness and cost of mining from energy to technology, we can potentially obtain a more sustainable cryptocurrency.}

Building a puzzle that can only be solved by quantum computers requires a form of quantum advantage. While the literature explores many avenues towards quantum advantage \cite{LaRose2026}, the difficulty is verification.  Many near-term quantum-advantage experiments
and proposals are evaluated through sampled outputs, such as
random-circuit sampling~\cite{Arute19}, boson sampling~\cite{AA11}, and some
quantum-annealing protocols~\cite{King2023}.  Establishing from those samples alone that the
claimed quantum process was performed can require expensive classical
computation or comparison with data from another quantum device.

Recent concrete \PoQW\ proposals inherit this problem.  In the
annealing-based design~\cite{DWavePoQW}, the protocols include multi-basis readout, susceptibility measurements, and
entanglement witnesses, which require quantum or statistical validation. The
boson-sampling design~\cite{BosonPoW} cross-checks miners'
samples against one another.  In both cases, verification differs from the public classical check used in Bitcoin.

We take classical public verifiability to be essential for a currency, and we
ask:
\begin{quote}\itshape
Is there a proof of quantum work, efficiently verifiable by any classical
party, and yet infeasible to produce without a quantum computer?
\end{quote}

There is a second challenge.  Showing that a classical computer cannot solve a
puzzle does not show that mining requires a substantial amount of quantum
work.  The result may still allow a miner to do almost everything classically
and invoke a quantum computer only a few times.  This is the difference
between proving quantum \emph{capability} and proving quantum \emph{work}.  A
formal treatment of \PoQW\ should say how mining success depends on the
amount of quantum computation used.

Earlier \PoQW\ papers give weaker or informal connections between mining
success and the amount of quantum computation.  Some reward miners for
submitting more quantum samples~\cite{BosonPoW}.  Others discuss partial-work attacks and
possible protocol-level mitigations~\cite{DWavePoQW,BosonPoW}.  These are
important steps, but they do not prove that an arbitrary miner with a large
classical budget and only a small quantum budget cannot mine.  No prior
\PoQW\ result known to us proves that partial quantum mining is insufficient.

We therefore ask:

\begin{quote}\itshape
Can we construct a proof of quantum work with deterministic classical
verification such that a miner with only limited quantum access
has only a small probability of success?
\end{quote}

\subsection{Our results}\label{sec:results}

We answer this question affirmatively in the quantum random-oracle model
(\textsf{QROM}).  We give two \PoQW\ mining constructions for blockchain cryptocurrencies.  Their mining proofs are classical strings, and verification is public, deterministic, and classical. {In both constructions, no classical algorithm making polynomially many oracle queries can mine successfully except with negligible probability.}  The first construction, referred to as quantum-gated \PoQW, permits the difficulty-dependent computations to be classical. The second construction, referred to as {quantum-metered \PoQW, makes} the difficulty-dependent work itself quantum.

In the random-oracle model, ``work'' is naturally abstracted by oracle queries.
For example, finding an input that passes a target of density $2^{-d}$ requires
about $2^d$ classical queries for constant success.  The analogous resource for ``quantum work'' in
the \textsf{QROM} is the number of quantum oracle queries. 

\paragraph{A formal model of quantum work.}
Our first contribution is to provide a formalization for various notions in \PoQW\ with classical verification. Our syntax requires a public deterministic classical verifier.  We define
three security requirements: completeness, classical infeasibility, and a
metering guarantee.  Completeness says that an honest
quantum miner can mine efficiently.  Classical infeasibility says that a
polynomial-query classical miner cannot produce a valid block.  For the quantum-metered
\PoQW, quantum-query metering says that, even with polynomially many
classical queries, a miner that uses asymptotically fewer quantum queries than
the declared work scale has negligible success.

The distinction between classical infeasibility and quantum-query metering is
important.  Classical infeasibility is only the zero-quantum-query case.  It
excludes a fully classical miner, but says nothing about a miner that performs
almost all of its work classically and uses a quantum computer only a few
times.  Our hybrid metering theorem rules out this strategy.  To our
knowledge, our quantum-metered \PoQW\ is the first \PoQW\ construction that proves
partial quantum mining is insufficient.  

\paragraph{The Yamakawa--Zhandry relation.}
Both constructions use the Yamakawa--Zhandry relation~\cite{YZ2024}.  At
security parameter $\lambda$, fix a code
$\mathcal C_\lambda\subseteq\Sigma_\lambda^n$.  A random Boolean oracle $F$
takes a coordinate $i$ and a symbol $\sigma$.  A \textsf{YZ} solution is a codeword
$w=(w_1,\ldots,w_n)$ satisfying $F(i,w_i)=0$ at every coordinate.  It is a
classical string, checked with $n$ classical oracle queries and one
code-membership test.  Yamakawa and Zhandry showed that for a suitable code family, a quantum algorithm finds a solution efficiently,
whereas a classical algorithm with polynomial queries succeeds only with
exponentially small probability. We briefly describe our two constructions employing the \textsf{YZ} protocol. 

\paragraph{The quantum-gated construction:}
Our quantum-gated construction is a classically-verifiable \PoQW\ where proofs are generated as follows.  The miner first performs a search for an input whose hash is below a specific target, as in Bitcoin. Then, a successful input is used to determine a \textsf{YZ} relation.  The miner must then solve the puzzle using the quantum algorithm given in \cite{YZ2024} and include the resulting classical \textsf{YZ} solution in the block. Recall, solving the \textsf{YZ} relation requires quantum computation.

The adjustable difficulty is carried mainly by the target search at the start.  The quantum
computation to solve the \textsf{YZ} puzzle acts as a ``gate''.  {A fully
classical miner making polynomially many oracle queries passes this gate only with negligible probability.}  However, a miner with enough quantum
ability to solve the fixed \textsf{YZ} instances may perform most of its search
classically.  This is a feature of the quantum-gated construction.  It keeps the main
work close to ordinary hash-based mining.  It also gives an efficient public and classical verification procedure inherited from the \textsf{YZ} protocol.

A miner can instead apply Grover search to the input search and obtain the
usual quadratic query advantage over classical search~\cite{BBHT98}.  This gives a direct
computational reason to use quantum hardware for more than the final gate.  It
does not, by itself, show that most of the computation or work was quantum.

\renewcommand{\thetheorem}{A}
\begin{theorem}[Quantum-gated \PoQW, informal]
\label{thm:informal-gated}
In the \textsf{QROM}, fix a security parameter $\lambda$ and a
difficulty $d=O(\log\lambda)$. There exists a $\PoQW$ scheme where the honest miner succeeds in producing a valid proof using at most $2^d$ classical queries in expectation
and $O(\lambda)$ quantum queries to the random oracle. However, a fully classical miner making
$\poly(\lambda)$ queries succeeds with negligible probability. Meanwhile, the public verifier
makes $\Theta(\lambda)$ classical queries. 
\end{theorem}
\addtocounter{theorem}{-1}

\paragraph{The quantum-metered \PoQW:}
Our quantum-metered \PoQW\ gives the stronger interpretation of \PoQW. In this construction, mining essentially just requires solving the \textsf{YZ} relation for a sufficiently long codeword, no hash target search is involved. In this construction, we show the miner {must make} a correspondingly larger number of quantum oracle queries to produce one \textsf{YZ} solution.

We prove a matching lower bound against arbitrary hybrid miners.  The miner
may interleave classical and quantum queries, choose its input adaptively,
and perform arbitrary computation between
queries.  We show that inverse-polynomial success requires a number of quantum
queries linear in the enlarged codeword length. Note that the honest \textsf{YZ} solver
also uses a linear number. Hence, the upper and lower bounds match up to
constant factors.  

This construction has public deterministic classical verification, however, verification time scales with the mining difficulty. {{At difficulty $d$, the codeword has} $N=\Theta(\lambda+2^d)$ symbols. The miner
must transmit all $N$ symbols, and every verifier makes $N$ puzzle
queries to check them. {In other words, the verifier has similar run-time as the miner, which is a significant limitation to our scheme.} In Bitcoin, a verifier can be swarmed by many candidate proofs, but it can quickly check them all. This is difficult to do if verification requires a lot of time.  We give two modifications that help resolve these issues by reducing the number of queries and the proof length.}

\paragraph{\texorpdfstring{{Shorter mining proofs.}}{Shorter mining proofs.}}
{
In Section~\ref{sec:merkle-yz},
we shorten the mining proof and verification queries using a Merkle tree. The miner stores the word
symbols and the bits of a proof of proximity in the leaves of one tree.
The root commits to both. The proof of proximity lets the verifier test
whether the word is close to a \textsf{YZ} codeword by reading only a few
word symbols and proof bits~\cite{BGHSV06proximity}.

The miner and verifier hash the root together with the data identifying
the puzzle instance to determine which entries the $t$ tests will read.
The miner sends the root, the selected entries, and the sibling hashes
needed to recompute the root from those entries. This lets the verifier
check that the entries belong to the committed tree and use them for both
the proximity tests and the puzzle checks. For the explicit \textsf{YZ}
code, the mining proof shrinks from $\Theta(N^2\log N)$ to $O(tN\log N)$
bits. The verifier makes at most $t$ classical puzzle queries and
$O(t\log N)$ additional hash queries to select and authenticate the entries.}

{
Applying these modifications still preserves the quantum work required for mining. An honest
miner succeeds with overwhelming probability using $O(N)$ quantum
puzzle queries. Even with polynomially many classical puzzle queries
and polynomially many total queries to the separate hash oracle,
inverse-polynomial success still requires $\Omega(N)$ quantum puzzle
queries.}

\renewcommand{\thetheorem}{B}
\begin{theorem}[Quantum-metered \PoQW, informal]
\label{thm:informal-metered}
In the \textsf{QROM}, fix a security parameter $\lambda$ and a
difficulty $d=O(\log\lambda)$. There exists a $\PoQW$ scheme where the honest
miner succeeds in producing valid proofs using
$O(\lambda+2^d)$ quantum queries to the random oracle. However, even with
$\poly(\lambda)$ classical queries, inverse-polynomial mining success
requires $\Omega(\lambda+2^d)$ quantum queries. The proof length is $O((\lambda+2^d)\log^3\lambda)$ bits. Meanwhile, verification uses $O(\log^3\lambda)$ classical queries.
\end{theorem}
\addtocounter{theorem}{-1}

\subsection{Related work}\label{sec:related}

\paragraph{Proof of quantum work from sampling.}
Annealing and boson sampling based schemes are \PoQW\ proposals aimed at
near-term quantum hardware~\cite{DWavePoQW,BosonPoW}.  Their main difference
from our work is verification.  They use quantum or statistical validation,
whereas our mining proofs are classical strings checked by a deterministic classical
algorithm. Moreover, these works do not provide a lower bound on the quantum work required to produce a valid proof. 

The authors of~\cite{DWavePoQW} explicitly discuss attacks in which a miner performs only part of
the intended quantum work and propose protocol-level responses to
them.  The authors of~\cite{BosonPoW} reward miners in proportion to the number
of committed quantum samples and analyze honest participation under economic
assumptions.  These works connect mining rewards to repeated
quantum computation.  However, neither gives a bound
on the quantum work needed to produce an accepted block.
Zhang, Zeng, and Yang~\cite{ZZY2026} use probabilistically verified
quantum blocks as periodic checkpoints in an otherwise classical \PoW\ chain.

\paragraph{Hybrid query bounds for classical proof of work.}
The closest formal result is due to Cojocaru, Garay, and Song~\cite{CojocaruGaraySong24}.  They do not use \textsf{YZ} relation. But they prove
tight bounds for algorithms that mix classical and quantum queries, and apply
them to ordinary hash-based blockchains {in the \textsf{QROM}}.  Their
result quantifies the quadratic search advantage, similar to Grover's algorithm, provided by quantum queries
in a classical proof-of-work puzzle.  Because that puzzle remains mineable
using only classical queries, it does not show that substantial quantum work
is necessary or that partial quantum mining is insufficient for a \PoQW\
scheme.

Cojocaru, Garay, Liu, and Song~\cite{CGLS2025} give general bounds {in the \textsf{QROM}} for algorithms that mix classical and quantum queries. However, applying their bound directly to our $N$-coordinate puzzle introduces a factor $2^{2N}$. When at least $N$ classical queries are allowed, the resulting bound exceeds $1$ and therefore gives no useful restriction on the success probability. Arora, Coladangelo, Coudron, Gheorghiu, Singh, and
Waldner~\cite{ACCGSW2023} build on the \textsf{YZ} relation to prove
separations for bounded quantum depth {in the \textsf{QROM}}. Their resource is depth,
whereas Theorem~\ref{thm:yz-mixed-query-hardness} bounds the total
number of quantum queries.

\paragraph{Proofs of quantumness.}
Proofs of quantumness test whether a device has quantum capability.
Trapdoor-claw-free protocols provide efficient classical verification, but the
verifier uses a secret trapdoor, so verification is not public
~\cite{BCMVV18,BKVV20,KMCVY22}. 
The \textsf{YZ} relation also gives a protocol {in the \textsf{QROM}} with public classical
verification that certifies randomness against provers making
subexponentially many adaptive quantum queries~\cite{CKMRST2026}.
Meier and Yamasaki~\cite{MY2026} use the same search problem to lower-bound
the heat dissipated by a cyclic classical machine that solves it with
constant probability in their oracle model.

\paragraph{Quantum money and mining-free currency.}
Quantum money places the quantum property in the coin rather than in the
mining process~\cite{Wiesner83,AC12,Zhandry21}.  Some payment proposals use
quantum unclonability to reduce reliance on a global
ledger~\cite{ColSat2020,Sattath2022}.  Our approach keeps blocks,
transactions, and coins classical.  Only miners require quantum hardware.
The two approaches therefore change different parts of a cryptocurrency
system.

\paragraph{Quantum attacks on Bitcoin and Grover mining.}
Another line of work studies how quantum algorithms affect existing
cryptocurrencies.  This includes Grover-accelerated mining and attacks on
digital signatures~\cite{QAttackBitcoin}.  Sattath identified an incentive
problem caused by a Grover miner's ability to choose its measurement time
after hearing about another block~\cite{Sattath20mining}.  The same issue can
arise in our constructions.
Sattath proposes a timestamp-sensitive tie-breaking rule and conjectures that
it makes this aggressive strategy ineffective. Such techniques may be adaptable to our constructions, but we do not explore this in our work. A full network and incentive analysis for our constructions remains open.

\subsection{Future direction}\label{sec:future}

Our constructions are unconditional {in the \textsf{QROM}}.  An important
open problem is to obtain similar results from concrete algebraic assumptions.
Factoring is an appealing candidate because it has an efficient quantum
algorithm~\cite{Shor1997} and classical verification.  However, our metering proof uses the
independence, Fourier structure, and list-recovery properties of a random
oracle.  It does not transfer directly to factoring or discrete logarithms.

A second goal is a construction suitable for near-term quantum hardware.  The
known Yamakawa--Zhandry solver requires fault-tolerant quantum computation.
Sampling-based proposals have a practical advantage here, but use statistical
or quantum verification.  It remains open to combine near-term quantum mining
and classical verification.

The quantum-metered \PoQW\ also raises a succinctness question.  {Even the shorter Merkle proof opens entire folded symbols, each of
which contains $\Theta(N\log N)$ bits.}  It would be valuable
to retain its quantum-query lower bound while making {both the mining-proof length and the verifier's total running time} independent
of the difficulty. 

Our formal results concern the mining layer.  A deployment must also analyze
chain growth, chain quality, network delay, difficulty adjustment, and miner
incentives.  Practical deployment also requires a fault-tolerant implementation
of the Yamakawa--Zhandry solver and a careful choice of concrete hash
functions.

\section{Technical overview}\label{sec:overview}

We now describe the two constructions {in the \textsf{QROM}} and the main proof ideas.  The quantum-gated
construction keeps verification independent of the difficulty but allows most of
the adjustable work to be classical.  The quantum-metered \PoQW\ requires more classical
verification and proves that the difficulty-dependent work must include many
quantum oracle queries.



In both constructions, let $H_{\mathsf{sel}},H_{\mathsf{qz}}$ be random oracles, $d$ be the difficulty parameter, and $\mathcal{C}$ be a suitable code family for the \textsf{YZ} relation. 

\subsection{\texorpdfstring{The quantum-gated construction}{The quantum-gated construction}}
{Let $I$ be a string that includes the public parameters, the hash of the previous block, and the new transaction that needs to be appended to the blockchain.} Mining, i.e. producing a block to validate this transaction, is done as follows.

The miner needs to find a string $r$, which is called the nonce, such that {$H_{\mathsf{sel}}(I,r)$} is smaller than a threshold. The threshold is chosen so that only a $2^{-d}$ fraction of inputs are below the threshold. Hence, choosing strings $r$ at random meets the target with
probability $2^{-d}$, {so a classical miner tests $2^d$ nonces in expectation.}
A quantum miner can instead use Grover search and reduce the query
cost to order $2^{d/2}$.

After finding a successful nonce $r^*$, the miner solves the \textsf{YZ} instance determined by the nonce. In particular, the nonce found is used in a new hash function {{$H'(i,\sigma):=\operatorname{first}(H_{\mathsf{qz}}(I,r^*,i,\sigma))$}} which is used as the hash in the \textsf{YZ} instance. {Here $\operatorname{first}$ returns the first output bit.} The miner runs the \textsf{YZ} solver to find a codeword in $\mathcal{C}$ {such that $H'(i,w_i)=0$ for every $i\in[n]$}.  The verifier tests code membership, and checks that the outputs of all $n$ indices of the codeword map to $0$. Its cost is independent of $2^d$.

Therefore, verification is classical, deterministic and independent of the difficulty parameter $d$. From the mining side, the miner can perform most of the ``work'', i.e. the search for a valid nonce, with classical computation and only needs quantum computation at the end to solve a \textsf{YZ} instance. Hence, quantum capability acts as a gate towards mining, but most of the computational work can be done classically.

\subsection{Quantum-metered \PoQW}

 Let $I$ contain the same public block data as above. The quantum-metered \PoQW\ is as follows. The scheme does not require searching for a nonce that maps below a certain target. The miner simply needs to solve a \textsf{YZ} puzzle that is determined by $I$ and some randomness. However, in this scheme, we use a longer codeword length i.e. {this puzzle has the {code $\mathcal C_d$ at parameter $\Lambda_d:=\lambda+2^d$, with codeword length $N:=N_d=\Theta(\lambda+2^d)$}. {For the sampled nonce $r$, define $F_{I,r}(i,\sigma):=\operatorname{first}(H_{\mathsf{qz}}(I,r,i,\sigma))$.} The miner solves this puzzle and the checker simply checks that the solution is valid: it is a {codeword $w$ in $\mathcal C_d$ such that $F_{I,r}(i,w_i)=0$ for all $i\in[N]$}.}

An honest miner succeeds with overwhelming probability using $O(N)$
quantum queries. Verification is deterministic and classical, using
$N$ oracle queries and one code-membership test. {For the explicit code family, $N$ increases in steps as $d$ grows.} {The allowed range $d=O(\log\lambda)$ keeps mining and verification polynomial-time in $\lambda$.}

\paragraph{The technical contribution.}
The main challenge is to prove that this quantum work is necessary.
Classical hardness of the \textsf{YZ} relation rules out purely classical
miners, but does not establish how many quantum queries a miner
needs when it can also make many classical queries.
Theorem~\ref{thm:yz-mixed-query-hardness} gives a quantitative lower
bound in precisely this setting. Applied to the enlarged instance, it shows that
inverse-polynomial mining success requires
$\Omega(N)=\Omega(\lambda+2^d)$ quantum queries, even with
{any polynomial number of classical queries, even when that number exceeds $2^d$. Note that this lower bound} is also optimal since the honest \textsf{YZ} solver can find a solution with $O(N)$ queries. We believe this quantum query lower bound on the \textsf{YZ} relation can have applications in other areas as well. 

\paragraph{Proof idea.}
We want to show that solving the \textsf{YZ} relation, i.e. {finding a codeword in $\mathcal C_d$} such that every component {maps to $0$ under the random oracle}, requires $\Omega(N)$ quantum queries to the random oracle. But how can we analyze the information gained from classical versus quantum queries when both may be interleaved adaptively? 

{The proof uses a careful analysis of the \textsf{YZ} solver} and combines the list-recovery property of the \textsf{YZ} code to limit the advantage gained from classical queries with
the quantum polynomial method~\cite[Lemma~4.1]{BealsEtAl2001} to limit the advantage gained from limited quantum queries.

The main idea is to identify a point in the execution when a candidate
solution still has many oracle values that have not been queried
classically. Quantum queries may already have revealed information
about these values, but the polynomial method limits how strongly
that information can favor a valid candidate.

Informally, list recovery says that a small set of possible symbols
at each coordinate can be consistent with only a limited number of
codewords. More precisely, if each coordinate is assigned a set of at
most $\ell$ symbols, then at most $L$ codewords have their symbols in
these sets on at least $(1-\zeta)N$ coordinates. We apply this property
to the sets of symbols queried classically.

Set
\[
 K:=\lceil(1-\zeta)N\rceil,
 \qquad
 m:=N-K=\lfloor\zeta N\rfloor.
\]
During the execution, we maintain a list of candidate solutions.
We add each candidate at the first moment when $K$ of its required
oracle inputs have been queried classically.
A classical query can cover at most one new coordinate of a given
candidate, so exactly $m$ of its inputs remain unread classically
when it enters the list. For the candidate to be a valid solution, all these
$m$ oracle values must be zero. 

For the analysis, we append all $N$ of the verifier's classical
oracle queries after the miner outputs a candidate codeword, even
if some answers are nonzero. This ensures that every successful
output enters the candidate list, including an output produced
without any classical queries. These appended queries add no
quantum queries. They also add at most one symbol to each
coordinate's queried-symbol set, so each set has size at most
$C+1\leq\ell$. The list-recovery counting argument bounds the
{total number of candidates ever listed by $L$.} For the \textsf{YZ} parameters and a polynomial classical-query budget,
this number is subexponential in $N$.

Fix a transcript $\tau$ ending when a particular candidate codeword reaches $K$ recorded components. The transcript specifies the classical query inputs and
answers, measurement outcomes, and the candidate being listed.
It therefore fixes the tuple $U_\tau$ of its $m$ classically unread
inputs. Write $y=F(U_\tau)\in\{0,1\}^m$, and fix all other oracle
values and side-oracle resources. Let $\psi_\tau(y)$
be the unnormalized state of this branch of the computation,
including auxiliary registers. Its squared norm
\[
 p_\tau(y)=\|\psi_\tau(y)\|^2
\]
is the probability of reaching the transcript for these oracle
values. 

Each amplitude of $\psi_\tau(y)$ is a polynomial of degree at
most $Q$ in the bits of $y$. Initially, the amplitudes are
independent of these bits. A quantum query to an input $u_j$
whose value is $y_j$ acts on its answer bit as
\[
 |u_j,b\rangle
 \longmapsto
 (1-y_j)|u_j,b\rangle
 +y_j|u_j,b\oplus1\rangle.
\]
Thus one query multiplies existing amplitudes by factors of
degree at most one, increasing their degree by at most one.
This remains true for a superposition of inputs, since summing
the resulting contributions does not increase their maximum
degree. Every classical query along the fixed transcript is
outside $U_\tau$, so its answer is among the oracle values
already fixed. The operations selecting the transcript's
measurement outcomes are also independent of $y$.
Consequently, arbitrary interleaving of classical queries,
quantum queries, and measurements preserves the degree bound
of $Q$. On Boolean inputs, repeated powers can be removed using
$y_j^2=y_j$.

To turn this degree bound into a probability bound, expand the
branch state in parity functions:
\[
 \psi_\tau(y)
 =
 \sum_{\substack{J\subseteq[m]\\|J|\leq Q}}
 v_J\chi_J(y),
 \qquad
 \chi_J(y):=(-1)^{\sum_{j\in J}y_j}.
\]
Here the coefficients $v_J$ are vectors, and there are at most
$D:=\sum_{j=0}^{\min\{Q,m\}}\binom mj$ terms.
At $y=0^m$, every parity equals one, so all these terms can
contribute together. When averaged over uniform $y$, however,
distinct parities are orthogonal and their cross terms vanish.
Cauchy--Schwarz therefore gives
\[
 \|\psi_\tau(0^m)\|^2
 \leq
 D\sum_J\|v_J\|^2
 =
 D\,\mathbb E_y\|\psi_\tau(y)\|^2.
\]
Intuitively, the quantum queries can increase the relative
weight of the all-zero assignment by at most the number of
available parity terms.

Under the original random-oracle distribution, the assignment
$y=0^m$ has probability $2^{-m}$. Multiplying by this probability
and averaging over the fixed outside oracle values gives
\[
 \Pr[\tau\text{ is reached and }F(U_\tau)=0^m]
 \leq
 \beta(m,Q)\Pr[\tau\text{ is reached}],
\]
where $\beta(m,Q)=2^{-m}D$.

Finally, let $Z$ count the listed candidates whose $m$ unread values are all zero at the time of listing. Every successful
output contributes at least one such candidate and {there are at most $L$ listed candidates.} {A single execution can reach several listing transcripts, so $\sum_\tau\Pr[\tau\text{ is reached}]$ equals the expected number of listed candidates, which is at most $L$.} Summing the preceding bound yields
\[
 \Pr[A\text{ succeeds}]
 \leq \mathbb E[Z]
 \leq
 \beta(m,Q)\sum_\tau\Pr[\tau\text{ is reached}]
 \leq
 L\beta(m,Q).
\]
When $Q$ is a sufficiently small constant fraction of $m$,
$\beta(m,Q)$ is exponentially small in $m=\Theta(N)$. More explicitly, we obtain the following result:

\paragraph{Theorem~\ref{thm:yz-mixed-query-hardness} (informal).}
Let $\mathcal C\subseteq\Sigma^N$ be a
$(\zeta,\ell,L)$-list-recoverable \textsf{YZ} code, and let $F$ be the
uniformly random Boolean oracle defining the \textsf{YZ} relation.
Suppose an algorithm $A$ {in the \textsf{QROM}} makes at most $C$ classical queries
and $Q$ quantum queries to $F$, in any order, with
{$C+1\leq\ell$. The probability that $A$ outputs a valid \textsf{YZ} solution is at most}
\[
 L\beta(m,Q),
 \qquad
 m:=\lfloor\zeta N\rfloor,
 \qquad
 \beta(m,Q):=
 2^{-m}\sum_{j=0}^{\min\{Q,m\}}\binom mj.
\]
For the \textsf{YZ} parameters and polynomial $C$, this probability is
$2^{-\Omega(N)}$ whenever $Q\leq\alpha m$ for a fixed
$0<\alpha<1/2$. Thus inverse-polynomial success requires
$\Omega(N)$ quantum queries.

\subsection{Shorter mining proofs with a Merkle tree}

In the quantum-metered construction, the verifier checks the puzzle at
all $N$ coordinates of one \textsf{YZ} codeword. A natural way to make the scheme more efficient is to check only $t$ randomly chosen positions. If each verifier
chose its own positions, however, two verifiers could disagree on the
same block. We use the Fiat--Shamir approach~\cite{FiatShamir86} to make
the choice public and deterministic. 

This approach saves puzzle queries, but the verifier still receives the
entire word to check code membership. To shorten the mining proof, we
use a proof of proximity~\cite{BGHSV06proximity}. This auxiliary string
lets the verifier test whether the proposed word agrees with some
\textsf{YZ} codeword on all but a small fraction of coordinates. Each
test reads only a few word symbols and proof bits.

More concretely, the miner builds one binary Merkle tree~\cite{DFMS22merkle}. It places
each word symbol and each bit of the proof of proximity in a separate
leaf. The miner hashes the leaves, and each internal node stores the
hash of its two children. The root $R$ commits to both the word and the
proof of proximity. The miner uses $H_{\mathsf{sel}}(\eta,R)$ to determine
which leaves the $t$ puzzle checks and the proximity tests will read. It
sends $r$, $R$, those leaf values, and the sibling hashes along their
paths to the root. The verifier computes the same challenge to determine
which leaves it should receive. The sibling hashes let it recompute $R$
from the opened values. If the root matches, the verifier runs the
puzzle and proximity checks on those values.

Proximity suffices because changing a symbol affects only the puzzle
check at that coordinate. If the committed word passes almost all
puzzle checks, a nearby codeword also passes almost all of them. The
security proof recovers such a codeword and applies the same
quantum-query lower bound.

The resulting quantum-metered \PoQW\ reduces the mining proof from
$\Theta(N^2\log N)$ to $O(tN\log N)$ bits, while its deterministic
classical verifier makes at most $O(t\log N)$ oracle queries.

\section{Preliminaries}\label{sec:prelim}
\subsection{Notation}

The security parameter is $\lambda$.
We write $[n]=\{1,\ldots,n\}$.
A function is negligible if it is $\lambda^{-\omega(1)}$.
We write $\negl(\lambda)$ for an unspecified negligible function.
The notation $\mathsf{desc}(\mathcal C_\lambda)$ means a succinct description
of the code and its algorithms; it is not an enumeration of its codewords.

The integer $d$ is the difficulty parameter: increasing $d$ increases the
intended mining work.  The setup fixes a constant $a>0$ and permits
\[
  0\leq d\leq d_{\max}(\lambda),
  \qquad
  d_{\max}(\lambda):=
  \min\!\left\{\lambda,\left\lfloor a\log_2\lambda\right\rfloor\right\}.
\]
Consequently, $2^d\leq\lambda^a$ for every allowed difficulty.  This
convention is used throughout the paper.  In particular, every advertised
mining and verification cost is polynomial in the security parameter.
The selector target is
\[
  T_d:=0^d\{0,1\}^{\lambda-d}.
\]
Its density is exactly $2^{-d}$.  The nonce length is $\rho=\rho(\lambda)=\poly(\lambda)$, where
\[
  \rho\geq d_{\max}(\lambda)+\lambda+4.
\]
This leaves far more nonce values than an honest search needs.{ For proof-length comparisons with the Merkle construction, we use its nonce length $\rho=\lambda+d_{\max}(\lambda)+4$ throughout.}

\subsection{The quantum random-oracle model}

For a function $H:\mathcal X\rightarrow\mathcal Y$, quantum access means access to
the unitary
\[
  \lvert x\rangle\lvert y\rangle
  \longmapsto
  \lvert x\rangle\lvert y\oplus H(x)\rangle.
\]
We use two independent random oracles:
\begin{align*}
 H_{\mathsf{sel}}&:\{0,1\}^{*}\longrightarrow\{0,1\}^{\lambda},\\
 H_{\mathsf{qz}}&:\{0,1\}^{*}\longrightarrow\{0,1\}^{\lambda}.
\end{align*}

Throughout the paper, algorithms' initial states, advice, and any
side-oracle resources are jointly independent of the sampled oracle under analysis.{ In the mining experiments, this independence holds jointly with respect to the pair $(H_{\mathsf{sel}},H_{\mathsf{qz}})$.}

We use the following standard random-oracle bound.

\begin{lemma}[Random-oracle search \cite{ZhandryCompressed,ChungFHL}]
\label{lem:ro-search}
Let $H:\mathcal X\rightarrow\{0,1\}^{\lambda}$ be random.
Let $T\subseteq\{0,1\}^{\lambda}$ have density $p$.
There is a universal constant $C_{\mathsf{srch}}$ such that every quantum
algorithm making at most $N$ queries and outputting one point $x$ satisfies
\[
 \Pr[H(x)\in T]
 \leq
 \min\{1,C_{\mathsf{srch}}(N+1)^2p\}.
\]
If all $N$ queries are classical, the upper bound is
$\min\{1,(N+1)p\}$.
\end{lemma}

\begin{lemma}[Amplitude amplification with unknown angle
  \cite{BHMT02,BBHT98}]\label{lem:aa}
Let $A$ be a unitary, and let $P$ mark its valid outputs.  Suppose
$\|PA\ket{0}\|^2\geq\ell>0$.  There exists a randomized amplitude-amplification
procedure that finds a marked output with probability at least
$1/4$ using $O(1/\sqrt\ell)$ applications of $A$, $A^\dagger$, and the
reflection $I-2P$.  
\end{lemma}

\subsection{The Yamakawa--Zhandry relation}
\label{sec:yz}

We use the folded Reed--Solomon code family from Yamakawa and Zhandry
\cite{YZ2024}. The following theorem is central for our work.

\begin{theorem}[Yamakawa--Zhandry \cite{YZ2024}]
\label{thm:yz}
There exist a constant $c\in(0,1)$, a polynomial $q_{\textsf{YZ}}$, and an explicit
family of folded Reed--Solomon codes
\[
  \mathcal C_{\lambda}\subseteq\Sigma_{\lambda}^{n},
  \qquad n=\Theta(\lambda),
  \qquad |\Sigma_{\lambda}|=2^{\lambda^{\Theta(1)}},
\]
with the following properties. {The query bounds in items~2 and~3 are in the \textsf{QROM}.}

\begin{enumerate}
\item Membership in $\mathcal C_{\lambda}$ is decidable in classical
      $\operatorname{poly}(\lambda)$ time.

\item Let $F:[n]\times\Sigma_{\lambda}\rightarrow\{0,1\}$ be random.
      There is a uniform quantum polynomial-time algorithm
      $\mathsf{Solve}_{\textsf{YZ}}^F$
      that makes at most $q_{\textsf{YZ}}(\lambda)$ queries and satisfies
      \[
      \Pr\left[
        w\in\mathcal C_{\lambda}
        \ \wedge\
        \forall i\in[n],\ F(i,w_i)=0
      \right]
      \geq 1-\negl(\lambda).
      \]
      The probability is over $F$ and the solver.

\item Every classical algorithm making at most $2^{\lambda^c}$ queries to $F$ satisfies
      \[
      \Pr\left[
        w\in\mathcal C_{\lambda}
        \ \wedge\
        \forall i\in[n],\ F(i,w_i)=0
      \right]
      \leq 2^{-\Omega(\lambda)}.
      \]
      The algorithm may be computationally unbounded; only its oracle-query
      count is restricted.
\end{enumerate}
\end{theorem}

\subsection{{Folding, proximity tests, and Merkle trees}}
\label{sec:folding-merkle}

Section~\ref{sec:merkle-yz} uses folded Reed--Solomon
codes~\cite[Sec.~4.3]{YZ2024}, proofs of
proximity~\cite[Def.~2.3]{BGHSV06proximity}, and Merkle
trees~\cite[Sec.~5]{DFMS22merkle}.

A Reed--Solomon codeword lists the evaluations $c_1,\ldots,c_{n_0}$ of a
low-degree polynomial at $n_0$ distinct field elements in a fixed order.
To \emph{fold} the word, group consecutive evaluations into equal-length
rows. Folding in pairs, for example, gives $(c_1,c_2),(c_3,c_4),\ldots$.
Each row is one \textsf{YZ} puzzle symbol. To \emph{unfold} a word,
concatenate its rows in order. The \emph{folded distance} between two
words of the same length is the fraction of rows in which at least one
entry differs.

A \emph{probabilistically checkable proof of proximity} (\textsf{PCPP})
lets a randomized verifier test whether a binary word is close to the code
by reading a few bits of the word and the proof. In the test used here, every encoded codeword
has a proof that always passes. If the word differs from every encoded
codeword on more than the prescribed fraction of bits, the verifier
rejects any proof with probability bounded below by a positive constant.

A binary \emph{Merkle tree} commits to an ordered list of values.
Each leaf stores the hash of one value. Each parent hashes the ordered
pair of hashes at its left and right children. The root hash is the
commitment. To open a position, the prover sends the value and the
sibling hash at each level on its path to the root. The verifier uses
the position to order each pair and recomputes only that path. It
accepts the opening if the result equals the commitment. In a complete
tree with $M=2^k$ leaves, one opening uses $k$ sibling hashes.

\section{First construction: quantum-gated \PoQW}
\label{sec:model}

We formalize a \PoQW\ with classical verification. Before introducing this, we define some terms. Informally, $\mathsf{pp}$ contains the public parameters generated during
setup, including the description of the \textsf{YZ} code. The value $\mathsf{prev}$
is the hash of the previous block, and $\mathsf{tx}$ is the transaction
data to be included in the new block. The difficulty $d$ determines the
selector target. The nonce $r$ is a string that the miner varies to try
different inputs without changing the block data. The context
$\mathsf{ctx}=(\mathsf{pp},\mathsf{prev},\mathsf{tx},d,r)$ collects these
values and specifies both the selector input and the \textsf{YZ} instance.

\begin{definition}[Classically verifiable \PoQW]
\label{def:cvqw}
A classically verifiable {proof of quantum work} (\PoQW) is a tuple
\[
  \Pi=(\mathsf{Gen},\mathsf{Mine},\mathsf{Chk})
\]
of algorithms with oracle access to a collection of random oracles
$\boldsymbol H$.  In our constructions,
$\boldsymbol H=(H_{\mathsf{sel}},H_{\mathsf{qz}})$.  The syntax is as follows.
\begin{itemize}
\item $\mathsf{Gen}(1^\lambda)$ is a classical probabilistic polynomial-time
      algorithm that outputs public parameters $\mathsf{pp}$.
\item $\mathsf{Mine}^{\boldsymbol H}
      (\mathsf{pp},\mathsf{prev},\mathsf{tx},d)$ is a quantum
      polynomial-time algorithm with oracle access.  It outputs a polynomial-length classical mining proof $\pi$ or
      $\bot$.
\item $\mathsf{Chk}^{\boldsymbol H}
      (\mathsf{pp},\mathsf{prev},\mathsf{tx},d,\pi)$ is a
      deterministic classical polynomial-time oracle algorithm that outputs $1/0$.
\end{itemize}
The difficulty satisfies
$0\leq d\leq d_{\max}(\lambda)$.
\end{definition}

When the oracle collection is clear from context, we suppress the superscript
$\boldsymbol H$ from $\mathsf{Mine}^{\boldsymbol H}$ and
$\mathsf{Chk}^{\boldsymbol H}$.

Each construction defines a context tuple from the public
parameters, block data, difficulty, and nonce.  The mining proof certifies that context.  Two mining proofs with the same context describe the same mining
outcome, even if their auxiliary data differ.

Unless stated otherwise, a one-block security experiment first runs
$\mathsf{Gen}(1^\lambda)$.  It fixes $(\mathsf{prev},\mathsf{tx},d)$
independently of the random oracles, samples those oracles, and then asks the
adversary for a mining proof.  Every preprocessing query is charged.

\begin{definition}[Completeness]
\label{def:completeness}
For every valid input and every allowed $d$, the honest miner is accepted with
probability at least $1-\negl(\lambda)$.
More explicitly, for public inputs $(\mathsf{prev},\mathsf{tx})$ fixed
independently of the random oracles,
\[
 \Pr_{\substack{
   \mathsf{pp}\leftarrow\mathsf{Gen}(1^\lambda)\\
   \pi\leftarrow\mathsf{Mine}^{\boldsymbol H}
       (\mathsf{pp},\mathsf{prev},\mathsf{tx},d)}}\!\left[
  \mathsf{Chk}^{\boldsymbol H}
    (\mathsf{pp},\mathsf{prev},\mathsf{tx},d,\pi)=1
 \right]
 \geq 1-\negl(\lambda).
\]
The probability is over the sampled random oracles and the internal randomness
and measurements of $\mathsf{Gen}$ and $\mathsf{Mine}$.  
\end{definition}

\begin{definition}[Classical infeasibility]
\label{def:classical-infeasibility}
For every fixed valid input chosen independently of the random oracles, every
possibly computationally unbounded classical algorithm $A$ making polynomially
many total oracle queries satisfies
\[
 \Pr_{\substack{
   \mathsf{pp}\leftarrow\mathsf{Gen}(1^\lambda)\\
   \pi\leftarrow A^{\boldsymbol H}
      (\mathsf{pp},\mathsf{prev},\mathsf{tx},d)}}\!\left[
  \mathsf{Chk}^{\boldsymbol H}
   (\mathsf{pp},\mathsf{prev},\mathsf{tx},d,\pi)=1
 \right]
 \leq\negl(\lambda).
\]
The probability is over the sampled random oracles and the internal randomness {of $\mathsf{Gen}$ and $A$.} 
\end{definition}

The two constructions meter different resources.  The following definition is
used only by the quantum-gated construction.

\begin{definition}[{Search metering}]
\label{def:gated-metering}
Let $A$
make at most $N$ queries to $H_{\mathsf{sel}}$, each classical or quantum, {and then output one mining proof at an allowed difficulty $d$.  Then,}
\[
 \Pr_{\substack{
   \mathsf{pp}\leftarrow\mathsf{Gen}(1^\lambda)\\
   \pi\leftarrow A^{\boldsymbol H}
      (\mathsf{pp},\mathsf{prev},\mathsf{tx},d)}}\!\left[
  \mathsf{Chk}^{\boldsymbol H}
   (\mathsf{pp},\mathsf{prev},\mathsf{tx},d,\pi)=1
 \right]
 \leq \min\{1,C_{\mathsf{srch}}(N+1)^2 2^{-d}\}
\]
for every valid $(\mathsf{prev},\mathsf{tx})$ fixed independently of the
sampled oracles. If its queries are classical, the bound is
$\min\{1,(N+1)2^{-d}\}$.
\end{definition}

The second construction uses a different, stronger quantum-query metering definition.

\subsection{Construction}
\label{sec:construction}

We first specify how the Boolean oracle used in Theorem \ref{thm:yz} is derived from our oracles.
For a string $u$, let $F_{u}(i,\sigma)$
be the first output bit of $H_{\mathsf{qz}}(u,i,\sigma)$.
For every fixed $u$, $F_{u}$ is a uniformly random Boolean oracle. These oracles have the form required for the \textsf{YZ} puzzle. 

\begin{construction}[Quantum-gated \PoQW]
\label{con:gated}
\begin{itemize}
\item \textbf{$\mathsf{Gen}(1^\lambda)$:}
Uses the code $\mathcal C_\lambda\subseteq\Sigma_\lambda^n$ from
Theorem~\ref{thm:yz} and outputs
\[
  \mathsf{pp}=(1^\lambda,\mathsf{desc}(\mathcal C_\lambda),
               n,\rho,d_{\max}),
\]
where $\rho,d_{\max}$ are as in Section~\ref{sec:prelim}. Here $n=\Theta(\lambda)$ is the number of coordinates in each codeword.

\item \textbf{$\mathsf{Mine}(\mathsf{pp},\mathsf{prev},\mathsf{tx},d)$:}
Outputs $\bot$ unless $0\leq d\leq d_{\max}$. {Samples uniformly random nonces $r\in\{0,1\}^{\rho}$ without replacement. For each sampled nonce, sets}
\[
  \mathsf{ctx}=(\mathsf{pp},\mathsf{prev},\mathsf{tx},d,r)
\]
and tests whether $H_{\mathsf{sel}}(\mathsf{ctx})\in T_d$.
Stops at the first successful nonce, or outputs $\bot$ if none succeeds
within $K_d:=\lceil\lambda2^d\rceil$ tests.
For the selected context, runs the \textsf{YZ} solver for $\mathcal C_\lambda$
with oracle $F_{\mathsf{ctx}}$.
If the solver aborts, outputs $\bot$.
Otherwise, outputs $\pi=(r,w)$, where $w$ is the solver's output.

\item \textbf{$\mathsf{Chk}(\mathsf{pp},\mathsf{prev},\mathsf{tx},d,\pi)$:}
Rejects malformed inputs and invalid difficulties.
Parses $\pi=(r,w)$ with $r\in\{0,1\}^{\rho}$,
recomputes $\mathsf{ctx}$, and accepts exactly when
\[
  \begin{gathered}
    H_{\mathsf{sel}}(\mathsf{ctx})\in T_d,\qquad
    w\in\mathcal C_\lambda,\\
    F_{\mathsf{ctx}}(i,w_i)=0\quad\text{for all }i\in[n].
  \end{gathered}
\]
\end{itemize}
The verifier makes one selector query and $n$ puzzle-oracle queries.
It also performs one code-membership test.
\end{construction}

\subsection{Completeness}

\begin{theorem}[Completeness]
\label{thm:completeness}
Construction~\ref{con:gated} satisfies Definition~\ref{def:completeness} {in the \textsf{QROM}}.
More precisely, the honest miner makes at most $2^d$ queries to $H_{\textsf{sel}}$ in
expectation and at most $K_d=\lceil\lambda2^d\rceil$ queries in the
worst case.
It succeeds with probability $1-\negl(\lambda)$.
After selecting $r$, it makes $O\bigl(q_{\textsf{YZ}}(\lambda)\bigr)$ queries to $H_{\mathsf{qz}}$.
\end{theorem}

\begin{proof}
Every fresh nonce meets the selector target with probability $2^{-d}$.
The oracle values on different nonces are independent.
The expected number of tested nonces is at most $2^d$.
The probability that none of the $K_d$ tested nonces meets the target is at
most
\[
 (1-2^{-d})^{K_d}
 \leq \exp(-K_d2^{-d})
 \leq \exp(-\lambda).
\]
The cap $K_d$ is polynomial because $2^d$ is polynomial in $\lambda$.

The puzzle oracle is independent of the selector oracle.
Thus, the selected context defines a fresh random oracle slice.
Theorem~\ref{thm:yz} shows that the solver's output passes the \textsf{YZ} checks
except with negligible probability. Together with the selector bound above,
this proves completeness.
\end{proof}

{Alternatively, Lemma~\ref{lem:aa} finds a successful selector input {in the \textsf{QROM}} with constant probability using $O(2^{d/2})$ quantum queries: by a Chernoff bound, the fraction of marked nonces is at least $2^{-d-1}$ with overwhelming probability. The subsequent \textsf{YZ} step is unchanged.}

\subsection{Classical infeasibility}

\begin{theorem}[Classical infeasibility]
\label{thm:classical-infeasibility}
Construction~\ref{con:gated} satisfies
Definition~\ref{def:classical-infeasibility} {in the \textsf{QROM}}.
In particular, every classical algorithm making $q=\operatorname{poly}(\lambda)$ {total oracle queries produces an accepted output with probability at most}
\[
  (q+1)2^{-\Omega(\lambda)}=\negl(\lambda).
\]
\end{theorem}

\begin{proof}
An accepted mining proof contains a \textsf{YZ} solution $w$ for the oracle slice indexed by $\mathsf{ctx}$.  We reduce finding such a solution to the
single-instance hardness in Theorem~\ref{thm:yz}.

Call the oracle slice indexed by $\mathsf{ctx}$ in the accepted
mining proof its \emph{output oracle slice}.
List the distinct, well-formed oracle-slice indices $u$ in the order in
which the adversary first makes a well-formed query of the form
$H_{\mathsf{qz}}(u,i,\sigma)$.  We call such an oracle slice a
\emph{queried oracle slice}.  Other inputs are answered by ordinary lazy sampling.  There are
at most $q$ queried oracle slices.  A
reduction first handles the case $q=0$, in which no queried output oracle slice is
possible.  Hence assume $q\geq1$ and choose a uniform index $J\in[q]$.
When the $J$-th new oracle slice is queried, the reduction uses the oracle of its \textsf{YZ} instance for
the first output bit of that oracle slice and samples the remaining output bits itself.  It
answers every other oracle slice by independent lazy sampling.  It can also simulate
the independent selector oracle.  {If {the adversary's output oracle slice is} the guessed oracle slice, the reduction outputs $w$.}

Let $p_{\mathsf q}$ be the probability that the adversary is accepted and its
output oracle slice was queried.  The reduction succeeds with probability at least
$p_{\mathsf q}/q$.  Theorem~\ref{thm:yz} therefore gives
$p_{\mathsf q}\leq q\,2^{-\Omega(\lambda)}$.

Let $p_{\mathsf u}$ cover an output oracle slice that was never queried.  Its $n$
required inputs $(\mathsf{ctx},i,w_i)$ are distinct.  Conditioned on
the adversary's complete classical transcript and output, these inputs are unqueried,
so their first output bits remain independent and uniform.  They are all zero
with probability $2^{-n}$.  The selector check can only lower this
probability.  Thus $p_{\mathsf u}\leq2^{-n}$.  Since $q$ is polynomial and
$n=\Theta(\lambda)$, $p_{\mathsf q}+p_{\mathsf u}$ is negligible.
\end{proof}

\subsection{Query lower bound}

{We show that constant mining success requires $N+1=\Omega(2^{d/2})$ selector queries, whether classical or quantum. When all selector queries are classical, constant success requires $N+1=\Omega(2^d)$.} 

\begin{lemma}
\label{lem:selector-bound}
Fix valid public inputs $(\mathsf{pp},\mathsf{prev},\mathsf{tx})$
and an allowed difficulty $d$, independently of the random oracles.
Let $A$ be a quantum algorithm {in the \textsf{QROM}}.
Suppose that $A$ makes at most $N$ total queries to
$H_{\mathsf{sel}}$ and outputs a mining proof $\pi$. Then
\[
  \Pr\!\left[
    \mathsf{Chk}(\mathsf{pp},\mathsf{prev},\mathsf{tx},d,\pi)=1
  \right]
  \leq
  \min\{1,C_{\mathsf{srch}}(N+1)^2 2^{-d}\}.
\]
If all selector queries are classical, the bound is
$\min\{1,(N+1)2^{-d}\}$.
\end{lemma}

\begin{proof}
Apply Lemma~\ref{lem:ro-search} to the target set $T_d$, whose density is
$2^{-d}$.
\end{proof}

To sum up, we have the following. 

\begin{corollary}[Full security]
\label{cor:construction-security}
Construction~\ref{con:gated} is a \PoQW\ puzzle in the \textsf{QROM}.
It satisfies completeness, classical infeasibility, and
search metering.
The verifier uses $n+1$ classical oracle queries and one code-membership test.
\end{corollary}

\begin{proof}
Completeness is Theorem~\ref{thm:completeness}.
Classical infeasibility is Theorem~\ref{thm:classical-infeasibility}.
Definition~\ref{def:gated-metering} is established by
Lemma~\ref{lem:selector-bound}.
The verification cost follows directly from the verifier.
\end{proof}

\section{Second construction: quantum-metered \PoQW}
\label{sec:quantum-query-metered}

This section gives a direct answer to the following question.  Suppose a
miner makes many classical random-oracle queries but only a few quantum
queries.  Can the classical work replace the quantum part of mining?

For the construction below, the answer is no.  We prove an explicit bound
that depends on the number of quantum queries and is essentially
independent of any polynomial classical-query budget.
\subsection{The hybrid query model}

We distinguish two ways of accessing $H_{\mathsf{qz}}$.

\begin{itemize}
\item A \emph{classical query} has a classical input and returns a measured
      classical answer.
\item A \emph{quantum query} applies the oracle unitary.  Its input
      may be in superposition.
\end{itemize}

An adversary may interleave the two kinds of queries in any order.  It may
also do arbitrary computation between queries.  Every preprocessing query is counted.

We write $C$ for the number of classical queries and $Q$ for the number of
quantum queries.  Both are worst-case bounds.

For the second construction, we use the same syntax, completeness, and
classical infeasibility as in Definitions~\ref{def:cvqw},
\ref{def:completeness}, and~\ref{def:classical-infeasibility}, respectively. However, we introduce a new definition to provide a lower bound on the number of quantum queries.

\begin{definition}[Quantum-query metering]
\label{def:coherent-metering}
Let $W(\lambda,d)$ be the work scale declared by a construction.  The
construction meters quantum queries at scale $W$ if the following holds for
every allowed difficulty function $d=d(\lambda)$ and every polynomial
$C=C(\lambda)$.  For every possibly computationally unbounded quantum
adversary $A$ that makes at most $C$ classical queries and
$Q=o(W(\lambda,d))$ quantum queries to the puzzle oracle,
\[
 \Pr_{\substack{
   \mathsf{pp}\leftarrow\mathsf{Gen}(1^\lambda)\\
   \pi\leftarrow A^{\boldsymbol H}
      (\mathsf{pp},\mathsf{prev},\mathsf{tx},d)}}\!\left[
  \mathsf{Chk}^{\boldsymbol H}
   (\mathsf{pp},\mathsf{prev},\mathsf{tx},d,\pi)=1
 \right]
 \leq\negl(\lambda)
\]
for every valid $(\mathsf{prev},\mathsf{tx})$ fixed independently of the
sampled oracles.   
\end{definition}{

For Construction~\ref{con:merkle-yz}, we additionally require the adversary to make at most polynomially many queries in total, classical or quantum, to $H_{\mathsf{sel}}$.}

\subsection{List recovery}

We need the list-recovery property that already underlies the classical \textsf{YZ}
lower bound.  We state it because it is also the main reason that classical
queries do not compensate for missing quantum queries.

\begin{definition}[List recovery]
\label{def:section-seven-list-recovery}
Let $\Sigma$ be an alphabet, let $N$ be the codeword length, and let
$0<\zeta<1$.  A code
$\mathcal C\subseteq\Sigma^N$ is
$(\zeta,\ell,L)$-list recoverable if the following holds.  For every choice
of sets $S_1,\ldots,S_N\subseteq\Sigma$ with $|S_i|\leq\ell$, there are at
most $L$ codewords $w\in\mathcal C$ for which
\[
  \bigl|\{i:w_i\in S_i\}\bigr|\geq(1-\zeta)N.
\]
\end{definition}

Thus $\ell$ bounds the number of candidate symbols at each coordinate,
$\zeta$ is the allowed fraction of missed coordinates, and $L$ bounds the
number of codewords that can agree with the candidate sets.

Yamakawa and Zhandry \cite{YZ2024} prove that there are constants
$0<c<c'<1$ and a constant $\zeta>0$ such that their folded
Reed--Solomon code at security parameter $\Lambda$ has the following
parameters, where $\widetilde O$ hides polylogarithmic factors:
\[
 \begin{split}
   N&=\Theta(\Lambda),\\
   \ell&=2^{\Lambda^c},\\
   L&=2^{\widetilde O(\Lambda^{c'})}.
 \end{split}
 \tag{1}\label{eq:section-seven-yz-parameters}
\]
In particular, $\log L=o(N)$, meaning that $\log L/N$ tends to zero.  These
are the parameters in the suitable-code lemma of Yamakawa and
Zhandry~\cite{YZ2024}.

\subsection{Limited-query hardness of the \textsf{YZ} relation}

We now use list recovery to establish the following lower bound on quantum queries needed to solve the \textsf{YZ} puzzle. 

\begin{theorem}[Hybrid-query hardness of \textsf{YZ}]
\label{thm:yz-mixed-query-hardness}
Let $\mathcal C\subseteq\Sigma^N$ be
$(\zeta,\ell,L)$-list recoverable, let $\mathcal E$ be a finite set of
contexts, and let
$F:\mathcal E\times[N]\times\Sigma\to\{0,1\}$ be uniformly random.
Consider an algorithm $A$ {in the \textsf{QROM}} with free access to side oracles. {Its initial state and side-oracle resources are jointly independent of $F$.}

It may arbitrarily interleave at most $C$
classical queries and $Q$ quantum queries, where $C+1\leq\ell$.
The probability that $A$ outputs $(\eta,w)$ satisfying
\[
 w\in\mathcal C
 \quad\text{and}\quad
 F(\eta,i,w_i)=0\quad\text{for every }i\in[N]
\]
{is at most $(C+1)L\beta(\lfloor\zeta N\rfloor,Q)$, where $\beta(m,Q):=2^{-m}\sum_{j=0}^{\min\{Q,m\}}\binom mj$.}
\end{theorem}

\begin{proof}
Set
\[
 K:=\lceil(1-\zeta)N\rceil,
 \qquad m:=N-K=\lfloor\zeta N\rfloor.
\]
We analyze a single execution of $A$. During that execution, we add
each candidate codeword, together with its context, to a list when
exactly $K$ of its oracle inputs have been queried classically.
Each candidate codeword is added only once for a given context.
At that point, its remaining $m$ oracle values must already be zero
if the candidate codeword is to pass verification. We bound the
expected number of candidate codewords in the list with this property
directly.

\smallskip
\noindent
\emph{Listing candidate codewords throughout the execution.}
Run $A$, keeping a classical transcript of its classical query inputs
and answers and its intermediate measurement outcomes.
These data are already classical, so keeping the transcript does not
disturb the execution. If $A$ outputs $(\eta,w)$ with $w\in\mathcal C$,
append the $N$ classical queries
\[
 (\eta,1,w_1),\ldots,(\eta,N,w_N),
\]
even if some answers are nonzero. The appended queries do not change
whether $A$ succeeds and add no quantum queries. They are used only
in the analysis.

For each context $\eta'$ and coordinate $i$, maintain the set
\[
 S_{\eta',i}:=
 \{\sigma:(\eta',i,\sigma)\text{ has been queried classically so far}\}.
\]
After each classical query, add to the list every candidate codeword
$v\in\mathcal C$, together with its context $\eta'$, that has not
already been added for that context and for which
\[
 \bigl|\{i:v_i\in S_{\eta',i}\}\bigr|\geq K.
\]
If several candidate codewords qualify at once, add them in a fixed
order before the next query. Updating this list uses only the
classical query inputs and the public code.

A single classical query increases the number of classically queried
inputs of a fixed candidate codeword by at most one. Consequently,
when a candidate codeword $v$ for context $\eta'$ is added to the list,
exactly $K$ of its inputs have been queried classically.
Its tuple of remaining inputs, ordered by coordinate, is
\[
 U:=\bigl((\eta',i,v_i):v_i\notin S_{\eta',i}\bigr).
\]
This tuple contains exactly $m$ distinct inputs. They may have appeared
in earlier quantum queries, and $A$ may query them classically later.
The execution continues normally after each candidate codeword is
added to the list.

There are at most $C+1$ contexts with classical queries: at most $C$
queried by $A$ and possibly its output context. Each final set
$S_{\eta',i}$ has size at most $C+1\leq\ell$, since verification adds
at most one symbol per coordinate. List recovery bounds the total
number of candidate codewords added to the list by
\[
 M:=(C+1)L,
\]
or by $M:=L$ when there is only one context. This bound holds on every
execution, regardless of the oracle answers.

\smallskip
\noindent
\emph{The random variable we will bound.}
Let $Z$ count the candidate codewords in the list for which the $m$
inputs not yet queried classically at the time of addition all have
oracle value zero. A successful output $(\eta,w)$
must have its candidate codeword added to the list, because the
appended queries eventually place $w_i$ in $S_{\eta,i}$ for all $i$.
Since all the oracle values associated with a successful output are
zero, this candidate codeword contributes to $Z$. Therefore
\begin{equation}
 \Pr[A\text{ succeeds}]\leq\Pr[Z\geq1]\leq\mathbb E[Z].
 \tag{2}\label{eq:yz-direct-count-success}
\end{equation}
Later queries can reveal the values counted in $Z$, but cannot change
them. It therefore suffices to analyze the execution up to the time
each candidate codeword is added to the list.

Let $r$ index a possible classical transcript ending immediately
after a candidate codeword is added to the list. It specifies all
classical outcomes up to that point, including intermediate
measurement outcomes, classical query inputs and answers, and the
candidate codeword being added together with its context.
Candidate codewords added after the same query have distinct indices.
Let $U_r$ be the tuple of $m$ inputs not yet queried classically,
as specified by this transcript. For a fixed oracle $f$, write
$p_r(f)$ for the probability that the execution reaches this
transcript. Linearity of expectation gives
\begin{align}
 \mathbb E[Z]
 &=\sum_r\mathbb E_f\!\left[
     \mathbf 1\{f(U_r)=0^m\}\,p_r(f)\right],
 \tag{3}\label{eq:yz-direct-good-records}\\
 \sum_r p_r(f)
 &=\mathbb E[\text{number of listed candidate codewords}\mid F=f]
 \leq M.
 \tag{4}\label{eq:yz-direct-record-count}
\end{align}
Here $\mathbf 1\{\cdot\}$ is the indicator of an event, and
$f(U_r)$ denotes the vector of oracle values at the entries of $U_r$.
The transcripts in these sums need not be mutually exclusive: one
execution can reach several of them, once for each candidate codeword
added to the list.

\smallskip
\noindent
\emph{A direct polynomial bound when a candidate codeword is added.}
Fix an index $r$. We express the probability of reaching this
transcript in terms of the amplitudes of the computation from its
original initialization up to the end of the transcript.
{Purify the initial state and dilate the private channels and
measurements, retaining their environment registers for the analysis.}
Include these and all auxiliary registers in the workspace. For a
workspace basis label $z$, let
\[
 a_{r,z}(f):=
 \langle z|M_{r,t}(f)\cdots M_{r,1}(f)|\psi_0\rangle.
\]
Here $|\psi_0\rangle$ is the original initial state, $t$ is the number
of operations up to the end of transcript $r$, and the $M_{r,j}(f)$
are its gates, oracle operations, and measurement operators for the
outcomes specified by $r$.
The Born rule gives
\begin{equation}
 p_r(f)=\sum_z|a_{r,z}(f)|^2.
 \tag{5}\label{eq:yz-direct-amplitudes}
\end{equation}
This
formula computes the probability of reaching transcript $r$, not a
probability conditioned on having reached it. 

Write $U_r=(u_1,\ldots,u_m)$, and split the oracle into
\[
 y:=(f(u_1),\ldots,f(u_m))\in\{0,1\}^m
 \quad\text{and}\quad
 h:=f|_{\mathcal X\setminus U_r},
 \qquad \mathcal X:=\mathcal E\times[N]\times\Sigma.
\]
In the restriction defining $h$, $U_r$ denotes the set of its entries.
For fixed $h$ and $z$, the amplitude $a_{r,z}(y,h)$ is a multilinear
polynomial of degree at most $Q$ in $y$. To see this, follow the matrix
product defining that amplitude from the beginning:

\begin{itemize}
\item Initial amplitudes and private operations are independent of $y$.
Side-oracle operations also contribute no dependence on $y$.
\item We use the standard amplitude-degree argument
in~\cite{BealsEtAl2001}. Recall that $y_j=f(u_j)$.
For an answer bit $b\in\{0,1\}$, a quantum query acts as
\[
 \ket{u_j,b}
 \longmapsto
 \ket{u_j,b\oplus y_j}
 =
 (1-y_j)\ket{u_j,b}+y_j\ket{u_j,b\oplus1}.
\]
All other registers are unchanged. This identity simply expresses
that the answer bit is unchanged when $y_j=0$ and flipped when {$y_j=1$. Consequently, each amplitude after the query is a sum
of previous amplitudes multiplied by either $y_j$ or $1-y_j$.}
If the previous amplitudes have total degree at most $q$ in $y$,
the new amplitudes therefore have total degree at most $q+1$.
This applies simultaneously to every input in a superposition:
linearity adds the corresponding contributions, and taking sums
does not increase their maximum degree. At inputs outside $U_r$,
the oracle values belong to the fixed restriction $h$, so these
components do not increase the degree in $y$.
\item {Every classical query in transcript $r$ is outside $U_r$.}
For a classical query $x$ with answer $a$ specified by $r$, its
oracle-dependent factor is the consistency indicator
$\mathbf 1\{h(x)=a\}$, which is constant in $y$.
{The measurement selecting its classical input, the measurement of $A$'s
classical output, and every other measurement operator specified by $r$
also have entries independent of $y$.}
\end{itemize}

There are at most $Q$ quantum queries up to the end of transcript $r$.
Reducing powers using $y_j^2=y_j$ on Boolean inputs gives the claimed
multilinear degree bound. This argument includes all quantum queries
up to that point, in any order with classical queries. The amplitude
may already contain substantial information about $y$; its degree
bounds how that information can affect the probability of reaching
transcript $r$.

For completeness, the resulting numerical bound follows from a short
Fourier calculation. Define the parity functions
\[
 \chi_J(y):=(-1)^{\sum_{j\in J}y_j},\qquad J\subseteq[m].
\]
Since $y_j=(1-\chi_{\{j\}}(y))/2$, the degree bound implies an expansion
\[
 a_{r,z}(y,h)
   =\sum_{\substack{J\subseteq[m]\\|J|\leq Q}}
       c_J(h)\chi_J(y).
\]
Here the coefficients also depend on the fixed indices $r,z$.
There are
\[
 D:=\sum_{j=0}^{\min\{Q,m\}}\binom mj
\]
terms. Since every $\chi_J(0^m)=1$, Cauchy--Schwarz gives
\[
 |a_{r,z}(0^m,h)|^2
   =\left|\sum_J c_J(h)\right|^2
   \leq D\sum_J|c_J(h)|^2.
\]
The parity functions are orthonormal under uniform $y$:
$\mathbb E_y[\chi_J(y)\chi_{J'}(y)]$ is one if $J=J'$ and zero
otherwise. Expanding the squared amplitude and averaging therefore gives
\[
 \sum_J|c_J(h)|^2
   =\mathbb E_y[|a_{r,z}(y,h)|^2].
\]
Consequently,
\[
 |a_{r,z}(0^m,h)|^2
 \leq D\,\mathbb E_y[|a_{r,z}(y,h)|^2].
\]

We now average over the original uniform oracle distribution. For the
fixed index $r$, the tuple $U_r$ is fixed, so $y$ is uniform and independent
of $h$ under this distribution. This does not assume that $y$ remains
uniform after observing transcript $r$: the dependence of that transcript
on $y$ is retained in $a_{r,z}(y,h)$. We obtain
\begin{align*}
 &\mathbb E_f\!\left[
   \mathbf 1\{f(U_r)=0^m\}|a_{r,z}(f)|^2\right]\\
 &\qquad=2^{-m}\mathbb E_h[|a_{r,z}(0^m,h)|^2]\\
 &\qquad\leq 2^{-m}D\,
       \mathbb E_{h,y}[|a_{r,z}(y,h)|^2]\\
 &\qquad=\beta(m,Q)\,\mathbb E_f[|a_{r,z}(f)|^2].
\end{align*}
Summing over $z$ and using~\eqref{eq:yz-direct-amplitudes} yields
\begin{equation}
 \mathbb E_f\!\left[
   \mathbf 1\{f(U_r)=0^m\}\,p_r(f)\right]
 \leq\beta(m,Q)\,\mathbb E_f[p_r(f)].
 \tag{6}\label{eq:yz-direct-history-bound}
\end{equation}

\smallskip
\noindent
\emph{Summing over the original execution.}
Combining~\eqref{eq:yz-direct-count-success}--\eqref{eq:yz-direct-record-count}
with~\eqref{eq:yz-direct-history-bound}, we conclude
\[
 \begin{aligned}
 \Pr[A\text{ succeeds}]
 &\leq\mathbb E[Z]\\
 &\leq\beta(m,Q)\sum_r\mathbb E_f[p_r(f)]\\
 &=\beta(m,Q)\,
       \mathbb E[\text{number of listed candidate codewords}]\\
 &\leq M\beta(m,Q).
 \end{aligned}
\]
Thus, for a single context,
\begin{equation}
 \Pr[A\text{ succeeds}]\leq L\beta(m,Q),
 \tag{7}\label{eq:one-yz-mixed-bound}
\end{equation}
and for arbitrary contexts,
\begin{equation}
 \Pr[A\text{ succeeds}]\leq(C+1)L\beta(m,Q).
 \tag{8}\label{eq:chosen-context-bound}
\end{equation}
Finally, average over any independent classical randomness fixed at the
outset. All probabilities then include the oracle and the full randomness
and measurement outcomes of the execution.
\end{proof}

\subsection{Construction}

For difficulty $d$, set
\[
  \Lambda_d:=\lambda+2^d.
  \tag{9}\label{eq:effective-security-parameter}
\]
Let $\mathcal C_d\subseteq\Sigma_d^{N_d}$ be the \textsf{YZ} code at parameter
$\Lambda_d$. By~\eqref{eq:section-seven-yz-parameters},
$N_d=\Theta(\lambda+2^d)$.

\begin{construction}[Quantum-metered \PoQW]
\label{con:scaled-yz}
\begin{itemize}
\item \textbf{$\mathsf{Gen}(1^\lambda)$:} {{Outputs $\mathsf{pp}=(1^\lambda,\rho,d_{\max},\mathsf{desc}(\mathcal{C}))$, where
$\rho,d_{\max}$ are as in Section~\ref{sec:prelim}.{ We write $\mathsf{codealg}$ for this code-family description.}}}

\item \textbf{$\mathsf{Mine}(\mathsf{pp},\mathsf{prev},\mathsf{tx},d)$:}
Outputs $\bot$ unless $0\leq d\leq d_{\max}$.
Samples a uniformly random nonce $r\in\{0,1\}^{\rho}$ and defines
\[
  \eta:=(\mathsf{pp},\mathsf{prev},\mathsf{tx},d,r),
  \tag{10}\label{eq:scaled-yz-context}
\]
\[
  F_\eta(i,\sigma):=\operatorname{first}
       \bigl(H_{\mathsf{qz}}(\eta,i,\sigma)\bigr),
  \tag{11}\label{eq:scaled-yz-oracle}
\]
where $\operatorname{first}$ returns the first output bit.
Runs the \textsf{YZ} solver for $\mathcal C_d$ with oracle $F_\eta$.
If the solver aborts, outputs $\bot$.
Otherwise, outputs $\pi=(r,w)$, where $w$ is the solver's output.

\item \textbf{$\mathsf{Chk}(\mathsf{pp},\mathsf{prev},\mathsf{tx},d,\pi)$:}
Rejects malformed inputs and invalid difficulties.
Parses $\pi=(r,w)$ with $r\in\{0,1\}^{\rho}$,
recomputes $\eta$, and accepts exactly when
\[
  w\in\mathcal C_d
  \quad\text{and}\quad
  F_\eta(i,w_i)=0\quad\text{for all }i\in[N_d].
  \tag{12}\label{eq:scaled-yz-validity}
\]
\end{itemize}
\end{construction}

Verification uses $N_d$ classical oracle queries and one code-membership
test. The mining proof has
$\rho+N_d\lceil\log_2|\Sigma_d|\rceil$ bits.

\begin{corollary}[Honest mining {in the \textsf{QROM}}]
\label{thm:scaled-yz-honest}
For fixed public inputs and an allowed difficulty, the honest miner can be
implemented using $O(N_d)=O(\lambda+2^d)$ quantum queries to
$H_{\mathsf{qz}}$, with acceptance probability $1-\negl(\lambda)$.
\end{corollary}

\begin{proof}
For each fixed nonce, $F_\eta$ is a random \textsf{YZ} oracle at parameter
$\Lambda_d$. Correctness therefore follows from Theorem \ref{thm:yz}.

However, \cite{YZ2024} does not explicitly show that a number of queries linear in $N_d$ is sufficient for the solver. We briefly outline why this is the case without getting into the details of the construction. The solver queries the oracle only to prepare $N_d$ coordinate states.
Except with probability $\negl(\Lambda_d)$ over the oracle, each fresh
attempt to prepare a coordinate state succeeds with probability at
least $1/3$, as established in the \textsf{YZ} correctness analysis.
Each attempt uses at most two queries to $H_{\mathsf{qz}}$.
Adding a cutoff after $6N_d$ attempts in total introduces at most
$e^{-N_d/4}$ additional abort probability on these oracles, by a
Chernoff bound.

Thus the miner uses at most $12N_d$ quantum queries and fails with
probability $\negl(\Lambda_d)+e^{-N_d/4}=\negl(\lambda)$.
{The same argument at parameter $\lambda$ gives $O(n)$ quantum queries for the \textsf{YZ} step of Construction~\ref{con:gated}.}

\end{proof}
\subsection{Quantum-query lower bound}

The following is the main theorem.  It counts quantum queries to the oracle
that defines the \textsf{YZ} instance.  

\begin{theorem}[Mostly classical mining is unsuccessful]
\label{thm:scaled-yz-hybrid}
Fix an allowed difficulty $d$, and let $N:=N_d$.  Let
\[
       m:=\lfloor\zeta N\rfloor.
\]
{Let $A$ be any quantum algorithm {in the \textsf{QROM}} whose initial state is independent of
$H_{\mathsf{qz}}$.}  It may choose its nonce and therefore its context
adaptively.  Suppose it makes at most $C$ classical queries and at most $Q$
quantum queries to $H_{\mathsf{qz}}$, with $C+1\leq\ell$.  Then

\begin{align}
\tag{13}\label{eq:main-hybrid-yz-bound}
\Pr_{\pi\leftarrow A(\mathsf{pp},\mathsf{prev},\mathsf{tx},d)}
  \!\left[
    \mathsf{Chk}(\mathsf{pp},\mathsf{prev},\mathsf{tx},d,\pi)=1
  \right]\leq
  (C+1)L\,2^{-m}
  \sum_{j=0}^{\min\{Q,m\}}\binom mj.
\end{align}
{Here $\ell$ and $L$ are the list-recovery parameters of
$\mathcal C_d$.}
\end{theorem}

\begin{proof}
We construct a \textsf{YZ} solver $B$ using the mining adversary $A$.
For the fixed public inputs and difficulty, let
\[
 \mathcal E_d:=
 \{(\mathsf{pp},\mathsf{prev},\mathsf{tx},d,r):
       r\in\{0,1\}^{\rho}\}.
\]
Algorithm $B$ is given oracle access to a uniformly random function
\[
 F:\mathcal E_d\times[N_d]\times\Sigma_d\to\{0,1\},
\]
and its goal is to output $(\eta,w)$ such that
$w\in\mathcal C_d$ and $F(\eta,i,w_i)=0$ for every $i\in[N_d]$.
It also has free access to an independent random oracle
$H_{\mathsf{side}}:\{0,1\}^{*}\to\{0,1\}^{\lambda}$, as permitted by
Theorem~\ref{thm:yz-mixed-query-hardness}.

Using these two oracles, $B$ constructs the oracle supplied to $A$.
For every input {$x=(\eta,i,\sigma)$} with
$(\eta,i,\sigma)\in\mathcal E_d\times[N_d]\times\Sigma_d$, define
\[
 \widetilde H_{\mathsf{qz}}(x)
 :=
 F(\eta,i,\sigma)\,\|\,H_{\mathsf{side}}(x)_{2:\lambda},
\]
where the subscript $2:\lambda$ denotes all output bits after the first.
On every other input $x$, define
$\widetilde H_{\mathsf{qz}}(x):=H_{\mathsf{side}}(x)$.
Since $F$ and $H_{\mathsf{side}}$ are independent random functions,
$\widetilde H_{\mathsf{qz}}$ has exactly the distribution of
$H_{\mathsf{qz}}$.

Algorithm $B$ runs $A$ on
$(\mathsf{pp},\mathsf{prev},\mathsf{tx},d)$ with oracle
$\widetilde H_{\mathsf{qz}}$.
Each classical query is simulated using at most one classical query to
$F$ and free access to $H_{\mathsf{side}}$. {Each quantum query is simulated using at most one quantum query to
$F$, controlled on the input having the form specified above, together
with queries to $H_{\mathsf{side}}$.} Thus $B$ makes at most $C$ classical queries and $Q$ quantum queries
to $F$. Any independent side oracles available to $A$ are passed
through unchanged.

When $A$ outputs a well-formed proof $\pi=(r,w)$, algorithm $B$ outputs
$(\eta,w)$, where
$\eta=(\mathsf{pp},\mathsf{prev},\mathsf{tx},d,r)$.
Otherwise, it outputs $\bot$.
By construction, $B$'s output solves the Boolean \textsf{YZ} relation exactly
when $\mathsf{Chk}$ accepts $A$'s proof.
Since the simulation is exact, these events have the same probability.

Applying Theorem~\ref{thm:yz-mixed-query-hardness} to $B$, with
$\mathcal C=\mathcal C_d$ and $\mathcal E=\mathcal E_d$, gives
\[
 \Pr[B\text{ solves }F]
 \leq
 (C+1)L\beta(m,Q)
 =
 (C+1)L\,2^{-m}
 \sum_{j=0}^{\min\{Q,m\}}\binom mj,
\]
where $m=\lfloor\zeta N_d\rfloor$.
\end{proof}

The binomial sum gives a simple and useful threshold.  Let
\[
       h_2(x):=-x\log_2x-(1-x)\log_2(1-x)
\]
be binary entropy.  We use $\ln$ for the natural logarithm below.

\begin{corollary}[Linear quantum-query requirement {in the \textsf{QROM}}]
\label{cor:scaled-yz-queries}
Under the assumptions of Theorem~\ref{thm:scaled-yz-hybrid}, fix any constant
$0<\alpha<1/2$.  If $Q\leq\alpha m$, then
\[
 \Pr[\mathsf{Chk}\text{ accepts}]
 \leq
 (C+1)L\,2^{-m(1-h_2(\alpha))}.
 \tag{14}\label{eq:entropy-hybrid-bound}
\]
For every polynomial classical-query budget $C$, this probability is
$2^{-\Omega(N)}$ and hence negligible in $\lambda$.

More quantitatively, suppose the success probability is at least
$\varepsilon$ and $Q\leq m/2$.  Then
\[
 Q\geq
 \frac m2-
 \sqrt{\frac m2
   \ln\!\left(\frac{(C+1)L}{\varepsilon}\right)}.
 \tag{15}\label{eq:inverted-hybrid-bound}
\]
Consequently, inverse-polynomial success with polynomial $C$ requires
\[
       Q=\Omega(N)=\Omega(\lambda+2^d).
 \tag{16}\label{eq:linear-work-consequence}
\]
\end{corollary}

\begin{proof}
For $Q\leq\alpha m< m/2$, the standard binomial-tail estimate gives
\[
       \sum_{j=0}^{Q}\binom mj\leq2^{m h_2(\alpha)}.
\]
Substitution in Theorem~\ref{thm:scaled-yz-hybrid} proves
\eqref{eq:entropy-hybrid-bound}.  By
\eqref{eq:section-seven-yz-parameters}, $m=\Theta(N)$ and
$\log L=o(N)$.  A polynomial value of $C$ contributes only $O(\log\lambda)$
to the logarithm.  Thus the negative term in the exponent remains
$\Omega(N)$.

For the quantitative statement, write $Q=m/2-s$.  Hoeffding's inequality
gives
\[
  2^{-m}\sum_{j=0}^{Q}\binom mj
  =\Pr[\operatorname{Bin}(m,1/2)\leq m/2-s]
  \leq e^{-2s^2/m}.
\]
If success is at least $\varepsilon$, Theorem~\ref{thm:scaled-yz-hybrid}
implies
\[
       \varepsilon\leq(C+1)L e^{-2s^2/m}.
\]
Solving for $s$ proves~\eqref{eq:inverted-hybrid-bound}.  If
$Q>m/2$, then $Q=\Omega(N)$ follows immediately from $m=\Theta(N)$.
Otherwise the quantitative bound applies.  If
$\varepsilon\geq1/\poly(\lambda)$ and $C=\poly(\lambda)$, then
$\ln((C+1)L/\varepsilon)=o(N)$.  The square-root term in
\eqref{eq:inverted-hybrid-bound} is therefore $o(N)$, which proves
\eqref{eq:linear-work-consequence}.
\end{proof}

In particular, even with polynomially many classical queries, a miner
using at most $2^{d/2}$ quantum queries has negligible success {in the \textsf{QROM}}, since
$2^{d/2}/(\lambda+2^d)\leq 1/(2\sqrt{\lambda})=o(1)$.

\begin{corollary}[Security of quantum-metered \PoQW]
\label{cor:scaled-yz-security}
Construction~\ref{con:scaled-yz} is a classically verifiable quantum-metered \PoQW\ in the \textsf{QROM}.  It
satisfies completeness, classical infeasibility, and quantum-query metering
at work scale
\[
        W(\lambda,d):=N_d=\Theta(\lambda+2^d).
\]
\end{corollary}

\begin{proof}
Completeness is Corollary~\ref{thm:scaled-yz-honest}.
For a polynomial classical-query bound $C$, we have $C+1\leq\ell$ for all
sufficiently large $\lambda$.  Set $Q=0$ in
Theorem~\ref{thm:scaled-yz-hybrid}.  The resulting bound is
$(C+1)L2^{-m}$, which is negligible because $m=\Theta(N_d)$ and
$\log L=o(N_d)$.  This proves classical infeasibility.

{Finally, if $Q=o(N_d)$, then $Q\leq m/4$ for all sufficiently large $\lambda$, since $m=\Theta(N_d)$. Applying Corollary~\ref{cor:scaled-yz-queries} with $\alpha=1/4$ gives success $2^{-\Omega(N_d)}=\negl(\lambda)$ for every polynomial classical-query budget.}  This is quantum-query metering according
to Definition~\ref{def:coherent-metering}.
\end{proof}

\begin{remark}[The efficiency tradeoff]
Because $2^d$ is polynomial, both mining and verification remain
polynomial-time.  However, verification now uses
$\Theta(\lambda+2^d)$ oracle queries. Its code-membership test takes $\poly(\lambda+2^d)$ time.  Thus this construction gives direct,
information-theoretic quantum-query metering in the \textsf{QROM}, at the cost of
verification work that grows with the difficulty.  Obtaining the same lower
bound with a mining proof and verifier whose
cost is independent of $2^d$ is not proved here.
\end{remark}

\section{Quantum-metered \PoQW\ with shorter mining proofs}
\label{sec:merkle-yz}

In this section, we reduce the proof size and verification queries by committing to the word together with a
{\textsf{PCPP} for the code in a single Merkle tree
(Section~\ref{sec:folding-merkle}).} The verifier
opens a few symbols and proof bits to test whether the committed
word is close to a codeword and whether few of its coordinates fail the puzzle.
Together these properties give a codeword with few failed coordinates.
Lemma~\ref{lem:sampled-yz-few-errors} bounds the probability of producing
such a codeword.
Chiesa, Di, Hu, and Zheng~\cite{CDHZ2026} study extraction from Merkle
commitments in the \textsf{QROM} even when a quantum query contains a
superposition of commitments.

We first show the following lemma that shows that generating a proof with a few errors still requires computational work. 

\subsection{Few Errors Lemma}

Fix valid public inputs and an allowed difficulty independently of the
oracles. Write $N=N_d$ and $m=\lfloor\zeta N\rfloor$, and use
$\ell,L,\beta$ from Theorem~\ref{thm:yz-mixed-query-hardness}.
Let $A$ make at
most $C$ classical and $Q$ quantum queries to $H_{\mathsf{qz}}$, and at
most $q$ queries in total to $H_{\mathsf{sel}}$. All budgets include
preprocessing. The initial state and any auxiliary oracles are jointly
independent of $(H_{\mathsf{qz}},H_{\mathsf{sel}})$.
For a well-formed proof $(r,w)$ with $w\in\mathcal C_d$, define its
set of failed coordinates by
\[
  E(r,w):=\{i\in[N]:F_\eta(i,w_i)=1\}.
\]

\begin{lemma}[Hardness of satisfying almost all coordinates]
\label{lem:sampled-yz-few-errors}
Suppose $C+1\leq\ell$. For every integer $0\leq e\leq N$, the probability {in the \textsf{QROM}}
that $A$ outputs a well-formed proof $(r,w)$ with $w\in\mathcal C_d$
and $|E(r,w)|\leq e$ is at most
\[
  (C+1)L\beta(m,Q)\sum_{j=0}^{e}\binom Nj .
\]
\end{lemma}

\begin{proof}
Fix $S\subseteq[N]$. Run $A$ with a modified puzzle oracle. On an
input $(\eta',i,\sigma)$ for the fixed public inputs and difficulty,
flip the first bit of $H_{\mathsf{qz}}(\eta',i,\sigma)$ if $i\in S$.
Apply this rule for every nonce and symbol. Keep all other bits and the
independent $H_{\mathsf{sel}}$ as sampled. Flipping a fixed set of bits preserves
the random-oracle distribution. The flip depends only on the query input,
so each classical or quantum query costs one query of the same kind.

Output the proof returned by $A$. For any well-formed output with
$w\in\mathcal C_d$, its error set under the modified oracle is exactly
$S$ if and only if it passes the full verifier of
Construction~\ref{con:scaled-yz} under the original oracle.
Theorem~\ref{thm:scaled-yz-hybrid} therefore bounds
the probability of this event by $(C+1)L\beta(m,Q)$. Summing over all
$S$ of size at most $e$ proves the claim.
\end{proof}

\subsection{Testing proximity to the folded code}

Fix an allowed difficulty $d$. Write $N=N_d$, $b=\log_2|\Sigma_d|$,
and $t=\lceil(\log_2(\lambda+1))^2\rceil$. We use the explicit folded
Reed--Solomon family of Yamakawa and Zhandry~\cite[Sec.~4.3]{YZ2024}.
Let $u=2^{\lfloor\log_2\Lambda_d\rfloor}$ and $n_0=u^2-1$. {The unfolded word has entries $c_j=p(g^j)$ for $j\in[n_0]$,
where $g$ generates $\mathbb F_{u^2}^{*}$.} The polynomial has degree at most $\lfloor\alpha n_0\rfloor$ for a fixed
$5/6<\alpha<1$.

{The folded word has} $N=u-1$ rows of
$u+1$ consecutive field elements. Each symbol has
$b=2(N+2)\log_2(N+1)$ bits. 

Let $h_2$ be binary entropy, and let $\zeta$ be the constant from the
list-recovery bound. Fix constants $0<\delta<1/2$ and $\gamma>0$ with
\[
 h_2(\delta)<\tfrac12\zeta(1-h_2(1/4)),
 \qquad \gamma<\min\{\delta/2,(1-\alpha)/4\}.
\]
The first condition makes the bound of the few-errors lemma exponentially
small for $e=\lfloor\delta N\rfloor$ and $Q\leq\lfloor\zeta N\rfloor/4$.
The second lets us recover a codeword from
a word within folded distance $\gamma$.

Changing one bit in every row changes
every puzzle symbol, even though it alters only a $1/b$ fraction of the
raw bits. To make a difference between symbols visible to this test,
we use a binary encoding $J$ of each $b$-bit symbol with constant
relative distance $\Delta>0$, polynomial block length, and efficient
encoding and recognition. One explicit choice is systematic. Append to
$a=(a_0,\ldots,a_{b-1})$ the bits
\[
   \operatorname{Tr}_{K/\mathbb F_2}\!\left(z\sum_{j=0}^{b-1}a_j x^j\right),
   \qquad (x,z)\in K^2 ,
\]
where $K$ is a binary field of size between $2b$ and $4b$.
Distinct messages give different polynomial values on at least half
of the $x$'s. For each such $x$, the trace bits differ on half of the
$z$'s. Including the systematic prefix gives relative distance at least
$1/8$. Write $J(v)=J(v_1)\cdots J(v_N)$ for the concatenated encoding.
If $v$ is at folded distance greater than $\gamma$ from $\mathcal C_d$,
then $J(v)$ is at relative bit distance greater than $\Delta\gamma$ from
$J(\mathcal C_d)$.

There is a polynomial-size Boolean circuit for membership in
$J(\mathcal C_d)$. It reads the systematic prefixes, checks their code
membership, and recomputes each inner encoding. Apply the circuit-value
\textsf{PCPP} of Ben-Sasson, Goldreich, Harsha, Sudan, and
Vadhan~\cite[Theorem~3.3]{BGHSV06proximity} at a fixed proximity
parameter smaller than $\Delta\gamma$. Its verifier uses $O(\log N)$
random bits and reads $O(1)$ bits from $J(v)$ and a polynomial-length
binary proof $a$. For $v\in\mathcal C_d$, an honest proof is computable
in polynomial time and passes for every random tape. If $v$ is at folded
distance greater than $\gamma$ from $\mathcal C_d$, every proof is
rejected with probability at least $1/2$. We use nonadaptive queries.
Equivalently, all positions on the decision tree of a constant-query
binary verifier can be opened in advance. A query to a bit of $J(v_i)$
is answered by opening the single folded symbol $v_i$ and computing the
bit locally.

\subsection{Construction}

The miner stores each folded symbol $w_i$ in its own Merkle leaf.
When a puzzle check selects coordinate $i$, the miner opens the whole
tuple $w_i$, and the verifier checks $F_\eta(i,w_i)=0$ with one puzzle
query.

For a context $\eta$ and tables $(v,a)$, one test uses a random tape
$s$ consisting of the \textsf{PCPP} coins and an independent string of
$\lceil\log_2 N\rceil$ bits representing an integer $z$. It runs
the proximity verifier and checks $F_\eta(i,v_i)=0$ at
$i=1+(z\bmod N)$. Both checks must pass. Each coordinate is chosen
with probability at least $1/(2N)$. Let $s_0=O(\log N)$ be the tape
length of one test, padded to a fixed length for each $d$. We run $t$
tests on the same tables. For all sufficiently large $\lambda$,
$t s_0\leq\lambda$ uniformly over the allowed difficulties.

We use the Merkle commit-and-open protocol of Don, Fehr, Majenz, and
Schaffner~\cite[Sec.~5]{DFMS22merkle}. Its challenge is a set of leaf
positions. To make the ordered test tapes recoverable from this set,
include one auxiliary zero leaf for each pair
$(j,s)\in[t]\times\{0,1\}^{s_0}$. Test $j$ on tape $s$ opens the leaf
$(j,s)$ in addition to the positions it reads. This adds one opening
per test and polynomially many leaves to the tree. Consequently,
distinct ordered tape lists specify distinct challenges, even when
two tapes happen to request the same symbols. All leaf positions,
types and lengths are public.

\begin{construction}[Quantum-metered \PoQW\ with Merkle verification]
\label{con:merkle-yz}
\begin{itemize}
\item \textbf{$\mathsf{Gen}(1^\lambda)$:}
Outputs $\mathsf{pp}=(1^\lambda,\rho,d_{\max},\mathsf{codealg})$ as
in Construction~\ref{con:scaled-yz}. Choose the admissible nonce length
$\rho=\lambda+d_{\max}+4$. The code, proximity circuit and verifier for
each $d$ are determined by the public algorithms above.

\item \textbf{$\mathsf{Mine}(\mathsf{pp},\mathsf{prev},\mathsf{tx},d)$:}
Outputs $\bot$ for an invalid difficulty. Samples a uniformly random nonce
$r\in\{0,1\}^\rho$, sets $\eta=(\mathsf{pp},\mathsf{prev},\mathsf{tx},d,r)$,
and runs the \textsf{YZ} solver with $F_\eta$ from
\eqref{eq:scaled-yz-oracle}. Outputs $\bot$ if the solver aborts or
returns a word outside $\mathcal C_d$. For its output $w\in\mathcal C_d$,
computes the honest proximity proof $a$ for $J(w)$. Builds a binary
Merkle tree on the $N$ folded symbols of $w$, the bits of $a$, and
the auxiliary zero leaves, in fixed order. Pads with zeros to a power
of two. Denote the number of leaves by $M$ and the root by $R$.
The tree uses the independent oracle $H_{\mathsf{sel}}$ with
$\lambda$-bit digests. Leaf hashing, hashing an ordered pair of child
digests, and hashing the challenge input use disjoint input encodings.

Reads the first $t s_0$ bits of $H_{\mathsf{sel}}(\eta,R)$ as $t$
successive test tapes. Outputs $(r,R,z_{\mathrm{open}})$, where
$z_{\mathrm{open}}$ contains the requested leaf values and the sibling
digests needed to recompute $R$. Shared positions and digests are
included once in canonical order.

\item \textbf{$\mathsf{Chk}(\mathsf{pp},\mathsf{prev},\mathsf{tx},d,\pi)$:}
Rejects invalid difficulties and malformed proofs. Recomputes $\eta$,
the $t$ tapes, and the requested positions from $(r,R)$. Checks the
types of the opened values, checks that the opened auxiliary leaves
are zero, and verifies the joint Merkle opening against $R$. Accepts
exactly when these checks pass, all $t$ proximity tests accept, and the
opened symbol $\sigma_i$ at each sampled puzzle coordinate $i$ satisfies
the \textsf{YZ} condition $F_\eta(i,\sigma_i)=0$.
\end{itemize}
\end{construction}

For the finitely many small parameters for which the stated code or
tape-length conditions fail, use Construction~\ref{con:scaled-yz}.

\subsection{Security and proof length}

\begin{theorem}
\label{thm:merkle-yz}
{In the \textsf{QROM},} Construction~\ref{con:merkle-yz} has completeness $1-\negl(\lambda)$
with $O(N)$ honest quantum puzzle queries. With polynomially many
classical puzzle queries and polynomially many total queries to
$H_{\mathsf{sel}}$, inverse-polynomial mining success requires
$\Omega(N)$ quantum puzzle queries. The proof has $O(tN\log N)$ bits.
For all sufficiently large $\lambda$, the deterministic classical
verifier uses at most $t$ puzzle queries and $O(t\log N)$ queries to
$H_{\mathsf{sel}}$.
\end{theorem}

\begin{proof}
By Corollary~\ref{thm:scaled-yz-honest}, the honest miner finds an exact
\textsf{YZ} solution except with negligible probability using $O(N)$
quantum puzzle queries. Every puzzle coordinate of this solution
passes. The honest proximity proof also passes for every choice of
test tape, by perfect completeness. Computing the proximity proof and
the Merkle tree requires only polynomial-time classical computation
and classical hash queries. This proves the honest-mining claim.

\paragraph{Recovering leaf values from a mining proof.}
Suppose a miner $A$ submits a proof $\pi=(r,R,z_{\mathrm{open}})$.
The nonce $r$ determines the puzzle context
$\eta=(\mathsf{pp},\mathsf{prev},\mathsf{tx},d,r)$.
The value $R$ is the claimed root of a Merkle tree whose leaves hold
the word symbols, the proximity proof bits, and the auxiliary zeros.
Hashing $(\eta,R)$ determines which leaves the verifier checks.
The opening $z_{\mathrm{open}}$ contains the values at those positions
and the sibling hashes needed to check them against $R$.

These openings let the verifier check one challenge. To apply
Lemma~\ref{lem:sampled-yz-few-errors}, our reduction needs to recover
a full codeword $w\in\mathcal C_d$ with at most
$e=\lfloor\delta N\rfloor$ failed puzzle coordinates for the same
$\eta$. A coordinate $i$ of a word $v$ fails if $F_\eta(i,v_i)=1$.
For the analysis, fix the puzzle oracle $H_{\mathsf{qz}}$ on all
inputs. This fixes $F_\eta$ for every nonce the miner might choose.
We average over $H_{\mathsf{qz}}$ below.

Let $A$ make at most $C$ classical and $Q$ quantum puzzle queries, and
at most $q$ queries in total to the commitment hash $H_{\mathsf{sel}}$,
including preprocessing. The reduction $B$ runs $A$ once and forwards
each puzzle query to its own puzzle oracle. It answers queries to
$H_{\mathsf{sel}}$ using the compressed random-oracle simulation of
Don, Fehr, Majenz, and Schaffner~\cite[Sec.~5]{DFMS22merkle}. This
simulation answers hash queries with exactly the distribution of a
random oracle and keeps a private quantum register.

Algorithm $B$ runs the classical verifier on $A$'s proof using the
same oracles. If the verifier rejects, $B$ outputs $\bot$. If it
accepts, $B$ measures the private register to obtain a list of hash
inputs and their outputs. Starting at $R$, it applies the Merkle
recovery algorithm of~\cite[Sec.~5.2]{DFMS22merkle}. At each node,
the algorithm looks in the list for an input whose hash is the node's
hash. At an internal node, a well-formed input gives the two child
hashes. At a leaf, it gives the leaf value.

We call the recovered values, together with their leaf positions, the
\emph{partial leaf table}. This table can contain values at positions
that $A$ did not open in $z_{\mathrm{open}}$. Algorithm $B$ applies
the procedure below to the partial leaf table. If the procedure
returns a codeword $w$, then $B$ outputs $(r,w)$ using $A$'s nonce.
Otherwise, it outputs $\bot$.

\paragraph{Recovering a codeword from the partial leaf table.}
A challenge passes on the partial leaf table if every requested value
is present and has the required type, the requested auxiliary leaves
contain zero, and the proximity and puzzle checks pass in each of the
$t$ tests. The requested auxiliary leaf $(j,s_j)$ identifies the
random tape $s_j$ used for test $j$. Thus different ordered lists of
tapes give different challenges. Choosing a uniform challenge therefore
amounts to choosing $t$ independent uniform tapes.

Let $\theta=1-\gamma/2$. We show that if the partial leaf table passes
more than a $\theta^t$ fraction of challenges, then $B$ can recover
the required codeword from it. First form a complete word $v$ and a
string $a$ for the proximity check. Keep every recorded word symbol
in $\Sigma_d$ and every recorded proximity proof bit. Fill all other
positions with zero, using the zero symbol in $\Sigma_d$ for a word
position. Every challenge that passed on the partial leaf table still
reads the same values.

Consider one test on these fixed $v$ and $a$. If $v$ differs from
every codeword in more than $\gamma N$ rows, the proximity check
rejects with probability at least $1/2$. If more than $\gamma N$
puzzle coordinates of $v$ fail, the puzzle check rejects with
probability at least $\gamma/2$, since each coordinate is selected
with probability at least $1/(2N)$. In either case, one test passes
with probability at most $\theta$. Since the $t$ tests use independent
tapes, all $t$ would pass with probability at most $\theta^t$.
This contradicts our hypothesis. Hence $v$ differs from some codeword
in at most $\gamma N$ rows, and at most $\gamma N$ puzzle coordinates
of $v$ fail.

To find this codeword, $B$ uses only $v$. It reads the rows of $v$ in
order to obtain $n_0=N(u+1)$ field elements $y_1,\ldots,y_{n_0}$.
Here \emph{Reed--Solomon decoding} means finding a polynomial $p$ of
degree at most $\lfloor\alpha n_0\rfloor$ whose evaluations at the
public points $g^1,\ldots,g^{n_0}$ satisfy
\[
  \bigl|\{j\in[n_0]:p(g^j)\ne y_j\}\bigr|\leq\gamma n_0 .
\]
The nearby codeword gives such a polynomial. Indeed, at most
$\gamma N$ rows differ, and each row contains $u+1$ field elements,
so at most $\gamma N(u+1)=\gamma n_0$ evaluations differ. The
polynomial is unique because two such polynomials would agree on at
least $(1-2\gamma)n_0>\alpha n_0$ distinct points and hence must
coincide.

Algorithm $B$ uses the standard polynomial-time Reed--Solomon
unique-decoding algorithm to find $p$. It groups the evaluations
$p(g^1),\ldots,p(g^{n_0})$ back into rows of $u+1$ to obtain
$w\in\mathcal C_d$. If no such polynomial is found, or if $w$
differs from $v$ in more than $\gamma N$ rows, the procedure returns
$\bot$. Otherwise, it returns $w$.

Under our hypothesis, the procedure returns the nearby codeword.
At every coordinate where $w_i=v_i$, the puzzle check gives the same
answer for both words. Thus $w$ can fail only at a coordinate that
already failed for $v$ or at a coordinate where the two words differ.
There are at most $\gamma N$ of each, so $w$ has at most
$\lfloor 2\gamma N\rfloor\leq e$ failed puzzle coordinates.
This codeword recovery procedure is deterministic and makes no puzzle oracle 
queries.

\paragraph{Bounding the probability that recovery fails.}
We apply the Merkle extraction bound for each fixed puzzle oracle
$H_{\mathsf{qz}}$. The instance in that bound is $\eta$, which
includes the nonce chosen by $A$. A witness is a codeword with at
most $e$ failed puzzle coordinates for $\eta$.

Let $\mathfrak S$ consist of all sets containing more than a
$\theta^t$ fraction of the challenges. Definition~3.5
of~\cite{DFMS22merkle} requires a deterministic polynomial-time
procedure that returns a witness whenever the partial leaf table
passes every challenge in some set in $\mathfrak S$. The procedure
above does this given only $\eta$ and the partial leaf table. A
uniform hash prefix gives uniform test tapes and hence a uniform
challenge. Every set outside $\mathfrak S$ therefore has probability
at most $\theta^t$.

Let $q_V=O(t\log N)$ bound the verifier's queries to
$H_{\mathsf{sel}}$, and set $\bar q=\max\{1,q+q_V\}$. The simulation
preserves the verifier's acceptance probability. By the extraction
bound of~\cite[Lem.~5.1 and Thm.~5.2]{DFMS22merkle} for $M$ leaves
and $\lambda$-bit hashes, the probability that the verifier accepts
\emph{and} $B$ fails to output a witness for $\eta$ is at most
\[
  \epsilon_{\mathrm{ext}}
  := (22M\log_2 M+60)\bar q^{\,3}2^{-\lambda}
       +20\bar q^{\,2}\theta^t .
\]
This bound holds for every choice of $H_{\mathsf{qz}}$. Algorithm $B$
accesses that oracle only through the queries made by $A$ and the
verifier. The verifier adds at most $t$ classical puzzle queries.
Thus $B$ makes at most $C+t$ classical and $Q$ quantum puzzle queries.

\paragraph{Quantum query lower bound.}
Let $p_B$ be the probability that $B$ outputs $(r,w)$ with
$w\in\mathcal C_d$ and at most $e$ failed puzzle coordinates for the
context determined by $r$. Averaging the extraction bound over
$H_{\mathsf{qz}}$ gives
\[
  \Pr[A\text{ produces an accepted proof}]
  \le p_B+\epsilon_{\mathrm{ext}} .
\]
For $m=\lfloor\zeta N\rfloor$ and $C+t+1\le\ell$,
Lemma~\ref{lem:sampled-yz-few-errors} bounds $p_B$. Substituting
that bound gives
\[
  \Pr[A\text{ produces an accepted proof}]
  \le (C+t+1)L\beta(m,Q)\sum_{j=0}^{e}\binom Nj
       +\epsilon_{\mathrm{ext}} .
\]

For polynomial $C$, the condition $C+t+1\le\ell$ holds for all
sufficiently large $\lambda$. If $Q\le m/4$, the binomial-tail bounds
give
\[
  \beta(m,Q)\sum_{j=0}^{e}\binom Nj
  \le 2^{-m(1-h_2(1/4))+N h_2(\delta)} .
\]
Since $h_2(\delta)<\zeta(1-h_2(1/4))/2$ and
$m=\lfloor\zeta N\rfloor$, the exponent is $-\Omega(N)$. The factor
$(C+t+1)L$ contributes only $o(N)$ to the base-two logarithm. Thus
the first term in the acceptance bound is $2^{-\Omega(N)}$.

For polynomial $q$, both $M$ and $\bar q$ are polynomial in $\lambda$.
The first term of $\epsilon_{\mathrm{ext}}$ is negligible because of
the factor $2^{-\lambda}$. The second is negligible because
$\theta<1$ is constant and $t=\Theta(\log^2\lambda)$, so
$\theta^t=2^{-\Omega(\log^2\lambda)}$. Hence mining success is
negligible whenever $Q\le m/4$. Since $m=\Theta(N)$,
inverse-polynomial success requires $\Omega(N)$ quantum puzzle
queries. Taking $Q=0$ gives classical infeasibility.

\paragraph{Proof length and verification cost.}
The tree contains $N$ word symbols, a proximity proof of polynomial
length in $N$, and $t2^{s_0}=\mathrm{poly}(N)$ auxiliary leaves.
After padding, it has $M=\mathrm{poly}(N)$ leaves and height
$O(\log N)$. Each test opens $O(1)$ leaf values. A word symbol takes
$b$ bits, and each other opened leaf contains one bit. Authenticating
one leaf takes at most $\log_2 M$ sibling hashes of $\lambda$ bits
each. Including the nonce and root, the proof therefore has
\[
  \rho+\lambda+O\bigl(t(b+\lambda\log N)\bigr)=O(tN\log N)
\]
bits, since $\rho=O(\lambda)$, $\lambda=O(N)$, and
$b=\Theta(N\log N)$. Sending the full word takes
$Nb=\Theta(N^2\log N)$ bits. The verifier uses $O(t\log N)$ queries
to $H_{\mathsf{sel}}$ to select and authenticate the openings, and
at most $t$ classical puzzle queries.
\end{proof}

\section{Instantiation, costs, and scope}\label{sec:instantiation}

\subsection{From random oracles to a hash function}

The proofs use the two independent random oracles
$H_{\mathsf{sel}}$ and $H_{\mathsf{qz}}$.  A candidate implementation can
derive both from one hash function by domain separation.  A quantum miner
also needs a reversible implementation of the hash function.

This replacement is heuristic.  In particular, the \textsf{YZ} analysis uses more
structure from a random oracle than Bitcoin's usual preimage-search argument.

The code must be the folded Reed--Solomon family covered by
Theorem~\ref{thm:yz}.  A plain Reed--Solomon code, or a different code family,
cannot be substituted without checking all hypotheses of the \textsf{YZ} theorem.

The two constructions use $d$ differently.  The quantum-gated construction asks for
$d$ leading zero bits in $H_{\mathsf{sel}}$, {so its selector uses $2^d$
queries on average.}  The quantum-metered \PoQW\ instead sets
$\Lambda_d=\lambda+2^d$ and uses the \textsf{YZ} code at that parameter.  Its codeword
length is $N_d=\Theta(\lambda+2^d)$.  

\subsection{Parameters and mining-proof sizes}

The global parameter range is
\[
  0\leq d\leq d_{\max}(\lambda)
  =\min\!\left\{\lambda,
       \left\lfloor a\log_2\lambda\right\rfloor\right\},
  \qquad
  \rho\geq d_{\max}(\lambda)+\lambda+4.
\]
Thus $2^d\leq\lambda^a$. The quantum-gated construction uses
$n=\Theta(\lambda)$.

Ignoring short framing fields, a mining proof for the quantum-gated construction has length
\[
  \rho+n\lceil\log_2|\Sigma_\lambda|\rceil
  \quad\text{bits}.
\]
A mining proof for the quantum-metered \PoQW\ has length
\[
  \rho+N_d\lceil\log_2|\Sigma_d|\rceil
  \quad\text{bits}.
\]
{Here $\lceil\log_2|\Sigma_d|\rceil=(\lambda+2^d)^{\Theta(1)}$, so the proof has $\rho+(\lambda+2^d)^{1+\Theta(1)}$ bits. Each puzzle-oracle input includes a symbol of $(\lambda+2^d)^{\Theta(1)}$ bits, and code membership is tested in $\poly(\lambda+2^d)$ time.}

\begin{table}[tbp]
\caption{The two constructions {in the \textsf{QROM}} and the resources proved in this paper.}
\label{tab:constructions}
\centering
\footnotesize
\renewcommand{\arraystretch}{1.15}
\setlength{\tabcolsep}{4pt}
\begin{tabularx}{\textwidth}{@{}>{\raggedright\arraybackslash}p{0.18\textwidth}
  >{\raggedright\arraybackslash}X>{\raggedright\arraybackslash}X@{}}
\hline
 & \textbf{Quantum-gated \PoQW} & \textbf{Quantum-metered \PoQW} \\
\hline
Honest mining &
{at most $2^d$ expected selector queries;} {$O(n)$ quantum puzzle-oracle queries} &
$O(N_d)$ quantum puzzle-oracle queries \\
\hline
Classical verification &
$1$ selector query; $n$ puzzle-oracle queries; $1$ code-membership test &
{$N_d$ puzzle-oracle queries; $1$ code-membership test} \\
\hline
Metered resource & {classical/quantum $H_{\mathsf{sel}}$ queries} &
quantum $H_{\mathsf{qz}}$ queries \\
\hline
Main bound &
{For $N$ selector queries, success is at most $O((N+1)^2 2^{-d})$ for quantum queries and $(N+1)2^{-d}$ for classical queries} &
$\Pr[\mathsf{accept}]\leq(C+1)L\beta(m,Q)$;\newline
{inverse-polynomial success needs $\Omega(N_d)$ queries} \\
\hline
\end{tabularx}
\end{table}

\paragraph{AI Acknowledgment}
The concepts and proof ideas of this work were mainly generated by the authors. We used ChatGPT 6 Astra to write an initial draft of the paper and then edited and improved it manually. The authors checked the paper carefully and take responsibility for any mistakes or issues.

\end{document}